\documentclass[a4paper,11pt]{article}
\usepackage[utf8]{inputenc}
\usepackage{amsmath}
\usepackage{amssymb}
\usepackage{tensor}
\usepackage{mathtools}
\usepackage{mathrsfs}
\usepackage{cite}
\usepackage{multirow}
\usepackage{framed}
\usepackage{graphicx}
\usepackage{shuffle}
\usepackage{breqn}
\usepackage{float}
\usepackage[colorlinks=true,urlcolor=blue,anchorcolor=blue,citecolor=blue,filecolor=blue,linkcolor=blue,menucolor=blue,linktocpage=true,pdfproducer=medialab,pdfa=true]{hyperref}
\usepackage{calc}
\usepackage{bm}
\usepackage{color}

\allowdisplaybreaks

\definecolor{camouflagegreen}{rgb}{0.47, 0.53, 0.42}

\makeatletter

\@addtoreset{equation}{section}

\def\draftdate{\relax}
\def\mda{\relax}
\def\mua{\relax}
\def\mla{\relax}
\def\draft{
\def\thtystars{******************************}
\def\sixtystars{\thtystars\thtystasr}
\typeout{}
\typeout{\sixtystars**}
\typeout{* Draft mode!
         For final version remove \protect\draft\space in source file *}
\typeout{\sixtystars**}
\typeout{}
\def\draftdate{\today}
\def\mua{\marginpar[\boldmath\hfil$\uparrow$]%
                   {\boldmath$\uparrow$\hfil}%
                    \typeout{marginpar: $\uparrow$}\ignorespaces}
\def\mda{\marginpar[\boldmath\hfil$\downarrow$]%
                   {\boldmath$\downarrow$\hfil}%
                    \typeout{marginpar: $\downarrow$}\ignorespaces}
\def\mla{\marginpar[\boldmath\hfil$\rightarrow$]%
                   {\boldmath$\leftarrow $\hfil}%
                    \typeout{marginpar: $\leftrightarrow$}\ignorespaces}
\overfullrule 5pt
\oddsidemargin -12mm
\marginparwidth 29mm
}

\def\starline{\hfil\strut\hfil\hbox to \textwidth {\stasr}\hfil}

\newcommand\nt         {\notag}

\def\beq{\begin{equation}}
\def\eeq{\end{equation}}
\def\bsp#1\esp{\begin{split}#1\end{split}}
\def\bal#1\eal{\begin{align}#1\end{align}}

\def\bleq#1{\begin{equation}
\label{eq:#1}
\end{equation}
\vspace{-40pt}
\begin{quote}\raggedright}
\def\eleq{\end{quote}}

\def\beeq{\begin{eqnarray}}
\def\eeeq{\end{eqnarray}}
\newcommand\bom[1]     {{\mbox{\boldmath $#1$}}}

\newcommand\as         {\ensuremath{\alpha_{\mathrm{s}}}}

\newcommand{\CA}       {C_{\mathrm{A}}}
\newcommand{\TR}       {T_{\mathrm{R}}}

\newcommand{\bT}       {\bom{T}}

\newcommand{\dd}{\text{d}}

\newcommand\qb         {{\bar q}}

\newcommand\Oe[1]      {\ensuremath{\mathcal{O}(\eps^{#1})}}

\newcommand{\ep}      {\varepsilon}
\newcommand{\eps}      {\varepsilon}

\newcommand{\rd}       {{\mathrm{d}}}
\newcommand{\PS}[1]    {\rd\phi_{#1}}

\newcommand\dsig[1]    {\rd\sigma^{{\rm #1}}}
\newcommand\dsiga[2]   {\rd\sigma^{{\rm #1,A}_{\scriptscriptstyle #2}}}

\newcommand{\cA}       {{\cal A}}
\newcommand{\cII}[1] {{\cal I}\kern-4pt *\kern-4pt{\cal I}_{#1}}
\newcommand{\cIJ}     {{\cal I}\kern-4pt *\kern-4pt{\cal J}}
\newcommand{\cJJ}[1] {{\cal J}\kern-4pt *\kern-4pt{\cal J}_{#1}}
\newcommand{\cJI}     {{\cal J}\kern-4pt *\kern-4pt{\cal I}}
\newcommand{\cJK}     {{\cal J}\kern-4pt *\kern-4pt{\cal K}}
\newcommand{\cKJ}[1] {{\cal K}\kern-4pt *\kern-4pt{\cal J}_{#1}}
\newcommand{\cKI}     {{\cal K}\kern-4pt *\kern-4pt{\cal I}}
\newcommand{\cKK}     {{\cal K}\kern-4pt *\kern-4pt{\cal K}}

\newcommand\SME[3]     {|{\cal M}_{#1}^{#2}{#3}|^2}

\newcommand{\mom}[1]   {\{p\}^{#1}}
\newcommand{\momb}[1]   {\{\bar{p}\}^{#1}}

\newcommand{\bSCS}[1]  {\bom{\mathrm C}\kern-2pt\bom{\mathrm S}_{#1}}

\newcommand{\calS}     {{\cal S}}
\newcommand{\cC}[2]    {{\cal C}_{#1}^{#2}}
\newcommand{\cS}[2]    {{\cal S}_{#1}^{#2}}

\newcommand{\cSCS}[2]  {{\cal C}\kern-2pt{\cal S}_{#1}^{#2}}

\newcommand{\IcC}[2]   {{\mathrm C}_{#1}^{#2}}
\newcommand{\IcS}[2]   {{\mathrm S}_{#1}^{#2}}

\newcommand{\IcSCS}[2]  {\mathrm{C}\kern-2pt\mathrm{S}_{#1}^{#2}}
\newcommand{\bI}       {\bom{I}}

\newcommand{\ti}[1]    {\tilde{#1}}

\def\s12{s_{ab}}

\newcommand\al	{\alpha}
\newcommand\be	{\beta}

\newcommand\lam	{\lambda}

\newcommand{\colorful}{CoLoRFulNNLO }

\begin{document}

\numberwithin{equation}{section}

\begin{titlepage}
\noindent
\noindent\hfill\mbox{BONN-TH-2026-24\quad PUBDB-2026-04170}\par
\vspace{0.6cm}
\begin{center}
\LARGE{\bf 
    \colorful for hadron collisions: integrating the double-unresolved subtraction terms
}\\ 
\vspace{1.4cm}

\large
C.~Duhr$^{\, a}$, F.~Guadagni$^{\, b}$, P.~Mukherjee$^{\, c}$, G.~Somogyi$^{\, d}$, F.~Tramontano$^{\, e}$\\
\vspace{0,5cm}
\normalsize
{\it $^{\, a}$
Bethe Center for Theoretical Physics and Cluster of Excellence ``Color meets Flavor'', Universit\"at
Bonn, 53115 Bonn, Germany}\\
{\it $^{\, b}$Physik-Institut, Universit\"at Z\"urich, 8057 Z\"urich, Switzerland}\\
{\it $^{\, c}$II. Institut f\"ur Theoretische Physik, Universit\"at Hamburg, Luruper Chaussee
149, 22761, Hamburg, Germany}\\
{\it $^{\, c}$HUN-REN Wigner Research Centre for Physics, Konkoly-Thege Mikl\'os u. 29-33, 1121 Budapest, Hungary}\\
{\it $^{\, e}$Dipartimento di Fisica Ettore Pancini, Universit\`a di Napoli Federico II and INFN - Sezione di
Napoli, Complesso Universitario di Monte Sant’Angelo Ed. 6, Via Cintia, 80126 Napoli, Italy}
\vspace{1.4cm}

{\large \bf Abstract}
\vspace{-0.2cm}
\end{center}
We present the analytic integration of the counterterms regularizing double-unresolved singularities in 
the computation of hadron-initiated color-singlet production processes at next-to-next-to-leading order using the  \colorful subtraction method. After a discussion of how the integrated counterterms can be recast in terms of distributions that can be convoluted with the parton distribution functions, we focus in detail on the analytic evaluation of all relevant integrals, and we obtain analytic results in terms of polylogarithms  that can be easily implemented into a numerical code. We also discuss how the results for the integrated counterterms can be assembled into an insertion operator acting on the Born cross section, and we explicitly illustrate its construction for the case of Higgs production in gluon-fusion in the heavy-top limit. 

\vspace*{0.3cm}
\end{titlepage}
\clearpage


\tableofcontents




\section{Introduction}

The Standard Model (SM) of particle physics has proven extraordinarily successful in describing the fundamental interactions of elementary particles across a vast range of experimentally accessible energies. Despite this success, it is widely believed that the SM is not the ultimate theory of nature and that new physics can eventually emerge at higher energy scales. Although experimental measurements occasionally exhibit deviations from SM predictions, such discrepancies have so far tended to diminish as both experimental precision and theoretical understanding improve, leaving no unambiguous signal of physics beyond the SM to date. This situation compels the particle physics community to pursue ever more refined probes of the SM. On the experimental side, this translates into the construction of increasingly sophisticated detectors and higher-luminosity colliders, along with the development of advanced analysis techniques. On the theoretical side, it necessitates predictions with commensurate precision.

A central ingredient in this endeavor is the calculation of perturbative cross sections at sufficiently high orders in the relevant coupling constants. While the formal framework for such computations is well established, their practical implementation is far from trivial. One of the main complications arises from the appearance of divergences associated with specific regions of phase space, which manifest themselves as infinities in intermediate steps of the calculation. Only after these singularities are properly treated can meaningful finite physical predictions be obtained.

The divergences encountered in perturbative quantum field theory calculations fall into two broad categories. Ultraviolet (UV) divergences originate from loop momenta probing arbitrarily short distances and are systematically removed through renormalization. Infrared (IR) divergences, instead, arise when massless particles become soft or collinear and affect both virtual corrections and real-emission contributions. Unlike UV divergences, their cancellation only occurs after combining different components of the perturbative expansion, making their treatment substantially more involved. 

One possibility for taming IR singularities is given by {local subtraction methods}. They aim at implementing fully local cancellations of the singularities at the integrand level. The formulation of a general local subtraction method at next-to-next-to-leading order (NNLO) is a very active field of research, and several approaches have been proposed~\cite{Gehrmann-DeRidder:2005btv,Czakon:2014oma,Caola:2017dug,Cacciari:2015jma,Magnea:2018hab,Herzog:2018ily}. In this work, we focus on a completely local subtraction framework referred to as the \colorful subtraction scheme~\cite{Somogyi:2006da}. Originally formulated for processes with a colorless initial state~\cite{Somogyi:2006da,Somogyi:2005xz,Somogyi:2006db,DelDuca:2015zqa,DelDuca:2016csb,DelDuca:2016ily,Somogyi:2020mmk,DelDuca:2024ovc}, the \colorful scheme has undergone significant developments over the past years. In particular, it has recently been extended to the computation of color-singlet production processes in hadronic collisions at NNLO accuracy~\cite{DelDuca:2024ovc}. In particular, all subtraction terms required to regulate double-real radiation involving initial-state partons have been constructed and validated~\cite{DelDuca:2025yph}. The natural next step is the analytic integration of these subtraction terms over the unresolved phase space. This task is technically demanding and is being carried out across a sequence of publications, and the integration of some classes of counterterms has already been discussed in refs.~\cite{VanThurenhout:2024hmd,Fekeshazy:2025ktp,Guadagni:2026bby}. One reason for this staged approach is that different subtraction terms require different integration strategies. Depending on their structure, we either rely on reverse unitarity~\cite{Anastasiou:2002yz,Anastasiou:2003yy} in conjunction with integration-by-parts (IBP) identities~\cite{Chetyrkin:1981qh,Tkachov:1981wb} and differential equations~\cite{Kotikov:1991pm,Gehrmann:1999as,henn2013multiloop}, or we use methods for direct integration in terms of multiple polylogarithms (MPLs)~\cite{Brown:2008um,Anastasiou:2013srw,Bogner:2014mha,Ablinger:2014yaa,Panzer:2014caa,Kardos:2025klp} by introducing an explicit parametric representation of the relevant phase space measure.

In the present paper, we focus on the analytic integration of the subtraction terms that regularize double-unresolved emissions. Working within dimensional regularization in $d = 4 - 2\varepsilon$ dimensions, the integrals must be evaluated through ${\cal O}(\varepsilon^0)$. 
The main result of this paper is to discuss the different integral families, and to summarize the main techniques employed for their analytic evaluation. We find that, up to the required order in the $\varepsilon$-expansion, we can evaluate all master integrals in terms of harmonic and multiple polylogarithms~\cite{Remiddi:1999ew,Goncharov:1998kja}. Our results for the integrated subtraction terms can be cast into the form of an insertion operator acting on the Born-level cross section, and we discuss the construction of this operator for the case of Higgs production in gluon fusion. In contrast to the case of jet production from colorless initial states, this operator now acquires a distributional character that acts on the parton distribution functions (PDFs). We show how to implement the distributions through a suitable subtraction procedure that renders all expressions finite and well suited for numerical implementations. The integrated subtraction terms derived here have been implemented in the publicly available \texttt{NNLOCAL} code~\cite{DelDuca:2024ovc} (\url{https://github.com/nnlocal/nnlocal}).

This paper is organized as follows: after giving a short review of the \colorful method in section~\ref{sec:review}, we discuss in section~\ref{sec:intA2} the general structure of the integrated double-unresolved subtraction terms. In sections~\ref{sec:soft-type} and~\ref{sec:collinear-type} we present the main results of our paper, namely the integration of the soft-type and collinear-type subtraction terms respectively. In section~\ref{sec:Iop} we discuss the combination of the integrated counterterms into an insertion operator acting on the Born cross section. In section~\ref{sec:conlusion} we draw our conclusions. We also include two appendices where we review some technical aspects of the analytic computation and we present the explicit results for the singular terms of the insertion operator for Higgs production in gluon fusion.

\section{Review of the \colorful subtraction method}
\label{sec:review}

In this section we give a brief review of the \colorful subtraction method for hadron-hadron collisions. We consider the scattering of two hadrons $h_A$ and $h_B$ with momenta $p_A$ and $p_B$, respectively, leading to the production of $m$ jets plus a color-singlet system denoted by $X$: 
\begin{equation}
    h_A(p_A) + h_B(p_B) \to X + m \mbox{ jets} \, .
\end{equation}
Using QCD factorization, we can cast cross sections involving hadrons in the initial state as a convolution of the partonic cross sections and PDFs of the incoming hadrons, 
\begin{equation}
\sigma_{AB}(p_A,p_B) = \sum _{a,b} \int _0^1 \dd x_a\,  f_{a/A}(x_a,\mu_F^2)\int _0^1 \dd x_b \, f_{b/B}(x_b,\mu_F^2)\, \sigma _{ab}(p_a,p_b;\mu_F^2)\, ,
\end{equation}
where the sum runs over all active parton species in the hadrons. Here $f_{a/A}(x_a,\mu_F^2)$ and $f_{b/B}(x_b,\mu_F^2)$ are the PDFs of the incoming hadrons, which are functions of the hadronic momentum fractions $x_{a,b}$ and the factorization scale $\mu_F$, while $\sigma_{ab}(p_a,p_b,\mu_F^2)$ are the partonic cross sections. They depend on the partonic momenta $p_a=x_ap_A$, $p_b=x_bp_B$ and can be computed in perturbation theory as a series expansion in the (renormalized) strong coupling $\alpha _s(\mu_R)$ (evaluated at the renormalization scale $\mu_R$). We define the perturbative expansion of the partonic cross sections as
\begin{equation}
    \sigma _{ab}(p_a,p_b;\mu_F^2) = \sum _{k=0}^\infty \sigma _{ab}^{\text{N}^k\text{LO}}(p_a,p_b;\mu_F^2,\mu_R^2)\, ,
\end{equation}
where the fixed-order cross sections $\sigma _{ab}^{\text{N}^k\text{LO}}(p_a,p_b;\mu_F^2,\mu_R^2)$ depend on both the factorization scale $\mu _F$ and the renormalization scale $\mu_R$. For readability, we will suppress the dependence on  $\mu_F$ and $\mu_R$ in the following. 

The partonic cross sections $\sigma _{ab}^{\text{N}^k\text{LO}}$ receive contributions from Feynman diagrams involving the exchange of $k$ additional massless partons (with respect to the leading-order process). They may be either real or virtual, weighted by appropriate measurement functions. The individual real and virtual contributions are IR divergent, and these divergences cancel after combining all contributions for the same value of $k$ (and performing mass factorization) by virtue of the Kinoshita-Lee-Nauenberg theorem~\cite{Kinoshita:1962ur,Lee:1964is}. We regulate both ultraviolet and IR divergences using dimensional regularization~\cite{tHooft:1972tcz,Bollini:1972ui,Cicuta:1972jf}, and we work in $d=4-2\varepsilon$ dimensions. We will be particularly interested in NNLO ($k=2$) corrections, in which case the cross section takes the form: 
\begin{align}
\label{eq:NNLO contribution}
    \sigma _{ab}^{\text{NNLO}}(p_a,p_b) & = \int _{X+m+2} \dd \sigma ^{\text{RR}} _{ab}(p_a,p_b) J_{X+m+2} + \int _{X+m+1} \bigg(\dd \sigma ^{\text{RV}} _{ab}(p_a,p_b) +\dd \sigma ^{C_1} _{ab}(p_a,p_b)\bigg)  J_{X+m+1} \nonumber\\
    &+  \int _{X+m} \bigg( \dd \sigma ^{\text{VV}} _{ab}(p_a,p_b) 
     + \dd \sigma ^{C_2} _{ab}(p_a,p_b)\bigg) J_{X+m}\,.
\end{align}
The right-hand side of eq.~\eqref{eq:NNLO contribution} involves phase space integrations over $X+(m+r)$-parton final states, with $0\le r\le 2$ (weighted by the IR and collinear-safe measurement function $J_{X+m+r}$), corresponding to the double-real (RR, two real emissions), real-virtual (RV, one real emission and one virtual emission), and double-virtual (VV, two virtual emissions) contributions. The terms with superscript $C_1$ and $C_2$ are the mass-factorization counterterms that remove initial-state collinear singularities.

The sum in eq.~(\ref{eq:NNLO contribution}) is finite in $d=4$ dimensions. However, each  term in the sum is IR divergent and requires regularization. In order to evaluate the different phase space integrals numerically, they need to be rendered finite individually, e.g., by carefully subtracting the divergences from collinear and soft emissions and adding them back in integrated form. Here we focus on the \colorful method, which uses the universal IR limits of QCD squared matrix elements to define local subtraction terms that cancel the singularities. The subtraction terms are organized according to the type of IR limit they regularize. For example, the double-real cross section is rendered finite by introducing the following counterterms
\begin{align}
     \sigma_{ab, \mathrm{reg.}}^{\text{RR}}(p_a,p_b) = \int _{X+m+2} \bigg\{&  \dd \sigma ^{\text{RR}}_{ab}(p_a,p_b) J_{X+m+2} - \dd \sigma _{ab}^{\text{RR}, A_1}(p_a,p_b) J_{X+m+1}\nonumber\\&- \dd \sigma _{ab}^{\text{RR}, A_2}(p_a,p_b) J_{X+m} + \dd \sigma _{ab}^{\text{RR},A_{12}}(p_a,p_b) J_{X+m} \bigg\} \, .
\end{align}
The counterterms are defined such that the integral on the right-hand side is convergent in $d=4$ dimensions and can be evaluated numerically: 
\begin{itemize}
    \item $\dd \sigma _{ab}^{\text{RR},A_1}$ cancels the singularities coming from a single-unresolved emission,
    \item $\dd \sigma _{ab}^{\text{RR},A_2}$ cancels the singularities from a double-unresolved emission,
    \item $\dd \sigma _{ab}^{\text{RR},A_{12}}$ cancels the singularities coming from iterated single-unresolved emission. 
\end{itemize}
The definitions of these approximate cross sections were given in ref.~\cite{DelDuca:2024ovc}. The subtraction terms need to be added back after integration over the phase space of the unresolved partons. This introduces poles in the dimensional regulator $\varepsilon$, which subsequently cancel against explicit IR poles from the virtual contributions. For this reason, it is most convenient to perform these integrals analytically, which is typically one of the major bottlenecks in the construction of most subtraction schemes. 

\section{The integrated approximate cross section}
\label{sec:intA2}
In this section we give a brief overview of the construction of the double-unresolved counterterms in color-singlet production in the \colorful subtraction method, which provide the integrands for the integrals that we will perform in the remainder of the paper. For details, we refer to ref.~\cite{DelDuca:2025yph}. We also discuss some technical aspects related to distributional expansions when performing the convolutions of the integrated counterterms with the PDFs.

\subsection{Review and definition of the counterterms}
The main focus of this paper is the integration of the counterterm $\dd \sigma _{ab}^{\text{RR},A_2}$ over the phase space of the two unresolved partons for a generic subprocess in color-singlet production ($m=0$). The integration of the remaining counterterms $\dd \sigma _{ab}^{\text{RR},A_{12}}$ and $\dd \sigma _{ab}^{\text{RR},A_{1}}$ is presented elsewhere~\cite{Fekeshazy:2025ktp}. Before we discuss how we perform these integrations, we review the structure of the counterterm $\dd \sigma _{ab}^{\text{RR},A_2}$, which provides our integrand. Schematically, the counterterm $\dd \sigma _{ab}^{\text{RR},A_2}$ takes the form
\begin{equation}
    \dd \sigma ^{\text{RR},A_2}_{ab} =   
    \frac{{\cal N}}{\omega(a)\omega(b)\Phi(p_a\cdot p_b)}\, 
    \sum_{\{2\}}\frac{1}{S_{\{2\}}}\,
    \PS{X+2}(\mom{}_{X+2};p_a+p_b) \,\cA_{2}^{(0)}\, .
\label{eq:dsigRRA2}
\end{equation}
Here ${\cal N}$ is an overall normalization constant that is irrelevant in the following,  $\Phi(p_a\cdot p_b)= 2p_a \cdot p_b$ is the flux factor, and the averaging factors associated with the number of colors and spins of the incoming partons are denoted by $\omega(a)$ and $\omega(b)$: 
\beq\bsp
    & \omega (q) = \omega(\bar{q}) = 2N_c\,, \\
    & \omega (g) = 2(1-\eps) (N_c^2 -1) \, .
    \label{eq:omega_def}
\esp\eeq
$\PS{X+2}(\mom{}_{X+2};p_a+p_b)$ is the usual phase space 
measure for the production of a color-singlet state $X$ and $2$ massless partons, whose momenta are collected in the set $\mom{}_{X+2}$,
\bal
\nonumber\PS{X+2}(\mom{}_{X+2}; p_a+p_b) &= (2\pi)^d\,\delta^{(d)}\left(p_a+p_b-p_X-\sum_{k=1}^{2}p_k\right)\,\frac{\dd^dp_X}{(2\pi)^{d-1}}\delta_+(p_X^2-m_X^2)\\
&\times \prod_{k=1}^{2}\frac{\dd^d p_k}{(2\pi)^{d-1}}\, \delta_+(p_k^2) 
\,.
\label{eq:PS3}
\eal
Finally, $\sum_{\{2\}}$ denotes the summation over the different partonic subprocesses, with $S_{\{2\}}$ the appropriate Bose symmetry factor for identical final-state partons.

For any subprocess at the NNLO level, double-unresolved singularities arise from several distinct kinematic configurations. For color-singlet production ($m=0$), the \colorful method organizes the subtraction term in the form~\cite{DelDuca:2025yph}:
\beq
\cA_{2}^{(0)} = 
	\frac12 \sum_{r \in F}
    \sum_{\substack{s \in F \\ s \ne r}}\bigg\{
	\cS{rs}{(0,0)} 
+
	\sum_{c \in I}\bigg[
	\cC{crs}{IFF (0,0)} 
	- \cC{crs}{IFF}\cS{rs}{(0,0)}
+	
	\sum_{\substack{d \in I \\ d \ne c}}\bigg(
	\cC{cr,ds}{IF,IF (0,0)}	
	- \cC{cr,ds}{IF,IF} \cS{rs}{(0,0)}
	\bigg)
	\bigg]\bigg\}\,,
\label{eq:A2full}
\eeq
where $I$ and $F$ represent the sets of initial- and final-state partons. The various terms in eq.~(\ref{eq:A2full}) have the following physical interpretation. The term $\mathcal{S}_{rs}^{(0,0)}$ denotes the double-soft counterterm, which accounts for the limit in which the final-state partons $r$ and $s$ are soft. The triple-collinear counterterm $\mathcal{C}^{IFF(0,0)}_{crs}$ describes the configuration in which the final-state partons $r$ and $s$ become collinear with the initial-state parton $c$. The term $\mathcal{C}_{crs}^{IFF}\mathcal{S}_{rs}^{(0,0)}$ corresponds to the overlapping limit in which the soft partons $r$ and $s$ are simultaneously collinear to the initial-state parton $c$. The double-collinear counterterm $\mathcal{C}_{cr,ds}^{IF,IF(0,0)}$ accounts for the case where parton $r$ becomes collinear with initial-state parton $c$, and parton $s$ becomes collinear with initial-state parton $d$. Finally, the term $\mathcal{C}_{cr,ds}^{IF,IF}\mathcal{S}_{rs}^{(0,0)}$ describes the configuration in which the soft partons $r$ and $s$ are collinear to the initial-state partons $c$ and $d$, respectively. Notably, terms relating to double-unresolved soft-collinear configurations (e.g., parton $s$ is soft, while parton $r$ is collinear to, say, parton $c$) do not appear in eq.~(\ref{eq:A2full}). Nevertheless, the sum of subtraction terms correctly reproduces the behavior of the squared matrix element in all double-unresolved limits, as discussed in detail in~\cite{DelDuca:2025yph}.

As mentioned above, the subtraction terms in eq.~\eqref{eq:A2full} are
constructed starting from the universal factorization formul\ae\ for QCD squared matrix elements in the unresolved limits~\cite{Altarelli:1977zs,Bassetto:1983mvz,Campbell:1997hg,Catani:1998nv,DelDuca:1999iql,Kosower:2002su}. More specifically, if we symbolically denote by $CT$ any of the doubly-unresolved subtraction terms in eq.~\eqref{eq:A2full}, we can schematically write
\begin{equation}
\label{eq:toyCT}
    CT = (8\pi\as\mu^{2\eps})^2\,
        {\mathrm{Sing}}^{(0)}_{2} \SME{\bar{a} \bar{b},X}{(0)} {(\bar{p}_a,\bar{p}_b;\momb{}_{X})}\,,
\end{equation}
where $\SME{\bar{a} \bar{b},X}{(0)}{}$ denotes the reduced leading-order squared matrix element for the production of the color singlet $X$, and $\mathrm{Sing}^{(0)}_{2}$ encodes the singular structure appropriate to the IR limit under consideration. Its explicit form generally involves Altarelli–Parisi splitting functions and/or eikonal factors, together with precise definitions of the associated kinematic variables such as momentum fractions and transverse momenta. The momenta $(\bar{p}_a,\bar{p}_b;\momb{}_{X})$ appearing in the reduced matrix element are obtained from the original partonic momenta through a double-unresolved momentum mapping,
\begin{equation}
\label{eq:mommapToy}
    (p_a,p_b;\mom{}_{X+2})\xrightarrow{\mathrm{Map}_{rs}}(\bar{p}_a,\bar{p}_b; \momb{}_{X})\,.
\end{equation}
Specifically, for the color-singlet case, the mapping $\mathrm{Map}_{rs}$ may correspond to a double-soft or an initial-state double-collinear mapping~\cite{DelDuca:2025yph}. In the following, it will be important that both these mappings rescale the initial-state momenta by some well-defined momentum fractions,\footnote{For the double-soft mapping $\zeta_a$ and $\zeta_b$ are equal.}
\beq
\label{eq:momsmapToy}
    \bar{p}_a = \zeta_a p_a
    \qquad\text{and}\qquad
    \bar{p}_b = \zeta_b p_b\,.
\eeq
The exact transformations of the final-state momenta will however play no role in the following. 

Turning to the integrated form of the approximate cross section in eq.~(\ref{eq:dsigRRA2}), we start with the generic expression
\beq
\int_2 \dd \sigma _{ab}^{\text{RR},A_2} = \frac{\cal N}{\omega(a)\omega(b)\Phi(p_a\cdot p_b)} 
\sum_{\{2\}}\frac{1}{S_{\{2\}}}\,
\int_2 \PS{X+2}(\mom{}_{X+2};p_a+p_b) 
\sum_{CT} CT\,.
\eeq
Here $\sum_{CT}$ denotes the sum over the various subtraction terms, as in eq.~(\ref{eq:A2full}). In order to reduce notational clutter, we focus in the following on some given subprocess and subtraction term and drop the corresponding summations (and Bose symmetry factor). Then, we recall from ref.~\cite{DelDuca:2025yph} that the momentum mappings imply that the double-real emission phase space can be written as a convolution of the mapped phase space with a measure $\PS{\rm{sing}}(p_r,p_s,\zeta_a,\zeta_b)$ appropriate to the two unresolved emissions (its precise form depends on the limit under consideration and will be given in subsequent sections), 
\beq
\PS{X+2}(\mom{}_{X+2};p_a+p_b) = 
\int_0^1 \dd \zeta_a\, \dd \zeta_b\, 
\PS{\rm{sing}}(p_r,p_s,\zeta_a,\zeta_b)\,
\PS{X}(\momb{}_{X}; \zeta_a p_a+\zeta_b p_b)\,.
\label{eq:PSfact}
\eeq
Using eqs.~(\ref{eq:toyCT}) and~(\ref{eq:PSfact}), we write a generic contribution to the integrated approximate cross section $\int_2 \dd \sigma _{ab}^{\text{RR},A_2}$ schematically as
\beq
\bsp
&
\left[\frac{\as}{2\pi} S_\eps \left(\frac{\mu^2}{s_{ab}}\right)^\eps\right]^2 
\int_0^1 \dd \zeta_a\, \dd \zeta_b\, 
\left[
\left(\frac{(4\pi)}{S_\eps} s_{ab}^{\eps}\right)^2
\frac{\omega(\bar{a})\omega(\bar{b})}{\omega(a)\omega(b)}\,
\zeta_a \zeta_b
\int_2 \PS{\rm{sing}}(p_r,p_s,\zeta_a,\zeta_b)\,
{\mathrm{Sing}}^{(0)}_{2} \right]
\\& \qquad\qquad\qquad\qquad\times
\frac{\cal N}{\omega(\bar{a})\omega(\bar{b})\Phi(\bar{p}_a\cdot \bar{p}_b)}
\PS{X}(\momb{}_{X}; \bar{p}_a + \bar{p}_b)
         \SME{\bar{a} \bar{b},X}{(0)} {(\bar{p}_a,\bar{p}_b;\momb{}_{X})}\,.
\esp
\label{eq:ICT}
\eeq
Notice that the factors on the second line are written such that they give the reduced Born cross section $\sigma^{\text{B}}_{\bar{a}\bar{b}}(\bar{p}_a, \bar{p}_b)$ with mapped momenta and flavors, and the integrated counterterm in the first line includes the ratio of averaging factors $\frac{\omega(\bar{a})\omega(\bar{b})}{\omega(a)\omega(b)}$, as well as the ratio of flux factors $\frac{\Phi(\bar{p}_a\cdot \bar{p}_b)}{\Phi(p_a\cdot p_b)} = \zeta_a \zeta_b$. Introducing the notation
\beq
[CT(\zeta_a,\zeta_b;\eps)] =
\left(\frac{(4\pi)}{S_\eps} s_{ab}^{\eps}\right)^2
\frac{\omega(\bar{a})\omega(\bar{b})}{\omega(a)\omega(b)}\,
\zeta_a \zeta_b
\int_2 \PS{\rm{sing}}(p_r,p_s,\zeta_a,\zeta_b)\,
{\mathrm{Sing}}^{(0)}_{2}\,,
\label{eq:ICTint}
\eeq
we can cast eq.~(\ref{eq:ICT}) in the compact form
\beq
[CT] \otimes \dd \sigma_{\bar{a}\bar{b}} = 
\int_0^1 \dd \zeta_a\, \dd \zeta_b\, [CT(\zeta_a, \zeta_b; \eps)] \dd \sigma_{\bar{a}\bar{b}}(\zeta_a p_a, \zeta_b p_b)\,,
\label{eq:ICTgen}
\eeq
where we have introduced the shorthand 
\beq
\dd \sigma_{\bar{a}\bar{b}}(p_a,p_b) 
= \left[\frac{\as}{2\pi} S_\eps \left(\frac{\mu^2}{s_{ab}}\right)^\eps\right]^2
\dd \sigma ^{\text{B}}_{\bar{a}\bar{b}}(p_a,p_b)\,.
\label{eq:sigmaabred}
\eeq

The integrated counterterms in eq.~(\ref{eq:ICTint}) are process-independent and can be computed once and for all, and their analytic evaluation is the main focus of this paper. 
They  are naturally classified into two categories based on the momentum mappings employed in their construction. The first category consists of the collinear-type counterterms $\mathcal{C}^{IFF(0,0)}_{crs}$ and $\mathcal{C}_{cr,ds}^{IF,IF(0,0)}$, which use the double-collinear-type momentum mapping. The second category comprises the soft-type counterterms $\mathcal{S}_{rs}^{(0,0)}$, $\mathcal{C}_{crs}^{IFF}\mathcal{S}_{rs}^{(0,0)}$ and $\mathcal{C}_{cr,ds}^{IF,IF}\mathcal{S}_{rs}^{(0,0)}$, which are defined using the double-soft momentum mapping. The details of these mappings are given in ref.~\cite{DelDuca:2025yph}. We will discuss the integration of each of these two classes in turn in subsequent sections.

\subsection{Distributional expansion of the counterterms}
\label{ssec:distexp}

The integrated counterterms depend on the dimensional regulator $\varepsilon$, and we need to compute the first few terms in the Laurent expansion of $[CT]$ around $\varepsilon=0$. However, in general the integration does  not commute with the expansion in $\varepsilon$, and we need to carefully subtract the divergences before expansion. In this subsection we discuss how we implement this step in practice.

The expression for the integrated cross section in eq.~\eqref{eq:ICTgen} involves the partonic cross section. In order to relate this to the hadronic one, we convolute with the PDFs and sum over parton flavors,
\beq
[CT] \otimes \dd \sigma_{AB} = 
\sum_{a, b}\int_0^1 \dd x_a\, \dd x_b\, f_{a/A}(x_a) f_{b/B}(x_b) \int_0^1 \dd \zeta_a\, \dd \zeta_b\, [CT(\zeta_a, \zeta_b; \eps)] \dd \sigma_{\bar{a}\bar{b}}(\zeta_a x_a p_A, \zeta_b x_b p_B)\,.
\label{eq:ICTgenhad}
\eeq
Notice that the reduced cross section in eq.~\eqref{eq:ICTgenhad} depends on all four integration variables. In practice, it is more convenient to simplify this dependence by performing the change of variables
\beq
x_a \to \frac{\eta_a}{\zeta_a}\,,
\qquad
x_b \to \frac{\eta_b}{\zeta_b}\,,
\label{eq:x2eta}
\eeq
which leads to\footnote{Notice that, although formally the limits of integration for $\eta_{a/b}$ are $0$ and $\zeta_{a/b}$, we can replace the upper limits by $1$ since the PDFs are zero whenever $\eta_{a/b} > \zeta_{a/b}$.} 
\beq
\bsp
[CT] \otimes \dd \sigma_{AB} &= 
\sum_{a, b}\int_0^1 \dd \eta_a\, \dd \eta_b\, 
\dd \sigma_{\bar{a}\bar{b}}(\eta_a p_A, \eta_b p_B)
\int_0^1 \dd \zeta_a\, \dd \zeta_b\, (\zeta_a \zeta_b)^{2\eps} [CT(\zeta_a, \zeta_b; \eps)]
\\ &\times
\frac{f_{a/A}(\eta_a/\zeta_a)}{\zeta_a} \frac{f_{b/B}(\eta_b/\zeta_b)}{\zeta_b}\,.
\esp
\label{eq:ICTgenhad2}
\eeq
The factor of $(\zeta_a \zeta_b)^{2\eps}$ appears when the transformation of eq.~\eqref{eq:x2eta} acts on $s_{ab} = x_a x_b s_{AB}$ in the reduced cross section in eq.~\eqref{eq:sigmaabred}.
The $\eps$-dependence of the integrated counterterms must be interpreted with care, because they include terms proportional to $(1-\zeta_{a/b})^{-1-n \eps}$, where $n$ is a non-zero integer. These terms are regular everywhere for $\eps=0$ except at $\zeta_{a/b}=1$, where they develop a pole. In order to avoid these endpoint singularities, the $\eps\to 0$ limit must be taken uniformly in $\zeta_{a/b}$. $[CT(\zeta_a, \zeta_b; \eps)]$ then defines a distribution (in $\zeta_{a/b}$) whose coefficients contain $\eps$-poles. In order to implement the action of this distribution explicitly, we proceed as in ref.~\cite{Fekeshazy:2025ktp} and set up an appropriate subtraction that regularizes the $\zeta_{a}$ and $\zeta_{b}$ integrations around one,
\bal
\nonumber&
[CT] \otimes \dd \sigma_{AB} = 
\sum_{a, b}\int_0^1 \dd \eta_a\, \dd \eta_b\, 
\dd \sigma_{\bar{a}\bar{b}}(\eta_a p_A, \eta_b p_B)
\int_0^1 \dd \zeta_a\, \dd \zeta_b\, 
\\ \nonumber&\quad \times \bigg\{ 
(\zeta_a \zeta_b)^{2\eps} [CT(\zeta_a, \zeta_b; \eps)]
\frac{f_{a/A}(\eta_a/\zeta_a)}{\zeta_a} \frac{f_{b/B}(\eta_b/\zeta_b)}{\zeta_b}
\\\label{eq:CTdistcoll0} &\quad
+
(\zeta_b)^{2\eps} (-\bom{L}_a + [\bom{L}_a]) [CT(\zeta_a, \zeta_b; \eps)]
f_{a/A}(\eta_a) \frac{f_{b/B}(\eta_b/\zeta_b)}{\zeta_b}
\\ \nonumber&\quad
+
(\zeta_a)^{2\eps} (-\bom{L}_b + [\bom{L}_b]) [CT(\zeta_a, \zeta_b; \eps)]
\frac{f_{a/A}(\eta_a/\zeta_a)}{\zeta_a} f_{b/B}(\eta_b)
\\\nonumber &\quad
+
(-\bom{L}_{ab} + \bom{L}_a \bom{L}_{ab}  + \bom{L}_b \bom{L}_{ab} + [\bom{L}_{ab}] - [\bom{L}_a \bom{L}_{ab}] - [\bom{L}_b \bom{L}_{ab}]) [CT(\zeta_a, \zeta_b; \eps)]
f_{a/A}(\eta_a) f_{b/B}(\eta_b)
\bigg\}\,.
\eal
Here $[CT(\zeta_a, \zeta_b; \eps)]$ is the integrated counterterm interpreted as a function (as opposed to a distribution), while $\bom{L}$ denotes a formal limit operator. For example, $\bom{L}_a [CT(\zeta_a, \zeta_b; \eps)]$ represents the leading singular behavior of $[CT(\zeta_a, \zeta_b; \eps)]$ as $\zeta_a\to 1$ in $d$ dimensions, 
\beq
\bom{L}_a [CT(\zeta_a, \zeta_b; \eps)] = \sum_i (1-\zeta_a)^{a_i+b_i\eps} g_i(\zeta_b; \eps)\,,
\label{eq:LaCT}
\eeq
where $a_i$ are all negative integers. Note that $g_i(\zeta_b; \eps)$ is independent of $\zeta_a$. In a similar fashion, $\bom{L}_{ab} [CT(\zeta_a, \zeta_b; \eps)]$ gives the singular behavior of $[CT(\zeta_a, \zeta_b; \eps)]$ as both $\zeta_a\to 1$ and $\zeta_b\to 1$,
\beq
\bom{L}_{ab} [CT(\zeta_a, \zeta_b; \eps)] = \sum_i (1-\zeta_a)^{a_i+b_i\eps} (1-\zeta_b)^{c_i+d_i\eps} g_i\left(\frac{1-\zeta_a}{1-\zeta_b}; \eps\right)\,.
\label{eq:LabCT}
\eeq
Once more, the $a_i$ and $c_i$ are negative integers. However, now the $g_i$ functions still depend on $\zeta_a$ and $\zeta_b$ through the ratio $\frac{1-\zeta_a}{1-\zeta_b}$. Finally, the iterated limits $\bom{L}_{a} \bom{L}_{ab} [CT(\zeta_a, \zeta_b; \eps)]$ and $\bom{L}_{b} \bom{L}_{ab} [CT(\zeta_a, \zeta_b; \eps)]$ correspond to the singular behavior of $\bom{L}_{ab} [CT(\zeta_a, \zeta_b; \eps)]$ as $\zeta_a$ or $\zeta_b$ approaches one, e.g., 
\beq
\bom{L}_{a} \bom{L}_{ab} [CT(\zeta_a, \zeta_b; \eps)] = \sum_i (1-\zeta_a)^{a_i+b_i\eps} (1-\zeta_b)^{c_i+d_i\eps} g_i(\eps)\,.
\label{eq:LaLabCT}
\eeq
Subtracting these limits renders the convolution integrals in $\zeta_a$ and $\zeta_b$ in eq.~\eqref{eq:ICTgenhad2} convergent. However, their integrated forms (over the appropriate variables) must be added back such as not to change the value of the full expression. We denote these integrated versions by $[\bom{L}]$, and we define
\bal
\nonumber
[\bom{L}_a][CT(\zeta_a, \zeta_b; \eps)] &= \int_0^1 \rd \zeta_a\, \bom{L}_a[CT(\zeta_a, \zeta_b; \eps)] \,,
\\\nonumber
[\bom{L}_b][CT(\zeta_a, \zeta_b; \eps)] &= \int_0^1 \rd \zeta_b\, \bom{L}_b[CT(\zeta_a, \zeta_b; \eps)] \,,
\\
[\bom{L}_{ab}][CT(\zeta_a, \zeta_b; \eps)] &= \int_0^1 \rd \zeta_a\, \int_0^1 \rd \zeta_b\, \bom{L}_{ab} [CT(\zeta_a, \zeta_b; \eps)] \,,
\\\nonumber
[\bom{L}_a \bom{L}_{ab}][CT(\zeta_a, \zeta_b; \eps)] &= \int_0^1 \rd \zeta_a\, \bom{L}_a \bom{L}_{ab}[CT(\zeta_a, \zeta_b; \eps)] \,,
\\\nonumber
[\bom{L}_b \bom{L}_{ab}][CT(\zeta_a, \zeta_b; \eps)] &= \int_0^1 \rd \zeta_b\, \bom{L}_b \bom{L}_{ab}[CT(\zeta_a, \zeta_b; \eps)] \,.
\eal
From eqs.~\eqref{eq:LaCT} and~\eqref{eq:LaLabCT} it is obvious that the integration of the single and iterated limits is trivial, 
\beq\bsp
[\bom{L}_a][CT(\zeta_a, \zeta_b; \eps)] &= \sum_i \frac{g_i(\zeta_b; \eps)}{1+a_i+b_i\eps}
\\
[\bom{L}_a\bom{L}_{ab}][CT(\zeta_a, \zeta_b; \eps)] &= \sum_i \frac{(1-\zeta_b)^{c_i+d_i\eps} g_i(\eps)}{1+a_i+b_i\eps}\,.
\esp\eeq
Clearly, when $a_i=-1$, these integrations introduce an additional $\eps$-pole, hence the $g_i$ functions must be computed to $\Oe{1}$. The integration of the double limit on the other hand is non-trivial and in practice requires a dedicated computation.

In order to write eq.~\eqref{eq:CTdistcoll0} in a more compact form, following refs.~\cite{DelDuca:2024ovc,Fekeshazy:2025ktp}, we introduce the coefficient functions of the distribution, defined as
\bal
\nonumber
CT(\zeta_a,\zeta_b;\eps|\zeta_a,\zeta_b) & = (\zeta_a \zeta_b)^{2\eps} [CT(\zeta_a,\zeta_b;\eps)]\,,
\label{eq:coll_coeff_fcns}\\
CT(\zeta_a,\zeta_b;\eps|1,\zeta_b) & = (\zeta_b)^{2\eps}(-\bom{L}_a + [\bom{L}_a]) [CT(\zeta_a,\zeta_b;\eps)]\,,
\\\nonumber
CT(\zeta_a,\zeta_b;\eps|\zeta_a,1) & = (\zeta_a)^{2\eps}(-\bom{L}_b + [\bom{L}_b]) [CT(\zeta_a,\zeta_b;\eps)]\,,
\\\nonumber
CT(\zeta_a,\zeta_b;\eps|1,1) & = (-\bom{L}_{ab} + \bom{L}_a\bom{L}_{ab} + \bom{L}_b\bom{L}_{ab} + [\bom{L}_{ab}] - [\bom{L}_a\bom{L}_{ab}] - [\bom{L}_b\bom{L}_{ab}]) [CT(\zeta_a,\zeta_b;\eps)]\,.
\eal
Then eq.~\eqref{eq:CTdistcoll0} becomes
\bal
\label{eq:CTdistcoll}
&
[CT] \otimes \dd \sigma_{AB} = 
\sum_{a, b}\int_0^1 \dd \eta_a\, \dd \eta_b\, 
\dd \sigma_{\bar{a}\bar{b}}(\eta_a p_A, \eta_b p_B)
\int_0^1 \dd \zeta_a\, \dd \zeta_b\, 
\\\nonumber &\quad \times \bigg\{ 
CT(\zeta_a, \zeta_b; \eps|\zeta_a,\zeta_b)
\frac{f_{a/A}(\eta_a/\zeta_a)}{\zeta_a} \frac{f_{b/B}(\eta_b/\zeta_b)}{\zeta_b}
+ CT(\zeta_a, \zeta_b; \eps|1,\zeta_b)
f_{a/A}(\eta_a) \frac{f_{b/B}(\eta_b/\zeta_b)}{\zeta_b}
\\ &\quad
+
CT(\zeta_a, \zeta_b; \eps|\zeta_a,1)
\frac{f_{a/A}(\eta_a/\zeta_a)}{\zeta_a} f_{b/B}(\eta_b)
+
CT(\zeta_a, \zeta_b; \eps|1,1)
f_{a/A}(\eta_a) f_{b/B}(\eta_b)
\bigg\}\,.
\nonumber
\eal
Note that in writing eq.~\eqref{eq:CTdistcoll} we assumed $\zeta_a$ and $\zeta_b$ to be independent variables. Hence this expression is valid for counterterms that are defined via the initial-state double-collinear mapping. For counterterms that use the double-soft mapping, we have $\zeta_a=\zeta_b$, and eq.~\eqref{eq:CTdistcoll} simplifies accordingly,
\beq
\bsp
[CT] \otimes \dd \sigma_{AB} &= 
\sum_{a, b}\int_0^1 \dd \eta_a\, \dd \eta_b\, 
\dd \sigma_{\bar{a}\bar{b}}(\eta_a p_A, \eta_b p_B)
\int_0^1 \dd \zeta 
\\ & \times \bigg\{ 
CT(\zeta; \eps|\zeta)
\frac{f_{a/A}(\eta_a/\zeta)}{\zeta} \frac{f_{b/B}(\eta_b/\zeta)}{\zeta}
+ CT(\zeta; \eps|1)
f_{a/A}(\eta_a) f_{b/B}(\eta_b)
\bigg\}\,,
\esp
\label{eq:CTdistsoft}
\eeq
where
\beq
CT(\zeta;\eps|\zeta) = \zeta^{4\eps} [CT(\zeta;\eps)]
\qquad\mbox{and}\qquad
CT(\zeta;\eps|1) = (-\bom{L}_\zeta + [\bom{L}_\zeta])[CT(\zeta;\eps)]\,.
\label{eq:soft_coeff_fcns}
\eeq

\section{Integration of the soft-type subtraction terms}
\label{sec:soft-type}

In this section we discuss the integration of the soft-type double-unresolved counterterms $\mathcal{S}_{rs}^{(0,0)}$, $\mathcal{C}_{crs}^{IFF}\mathcal{S}_{rs}^{(0,0)}$ and $\mathcal{C}_{cr,ds}^{IF,IF}\mathcal{S}_{rs}^{(0,0)}$.

\subsection{\texorpdfstring{Integration of $\mathcal{S}_{rs}^{(0,0)}$}{Integration of Srs00}}
\label{ssec:Srs}

The precise expression for the integrated counterterm was derived in ref.~\cite{DelDuca:2025yph} for both double-soft gluon and double-soft quark-antiquark emission. The following basic integrals need to be considered,
\bal
\left[\IcS{g g}{(0,0)}(\lam;\ep)\right]^{(ik,j\ell)} = &
	\left( \frac{(4\pi)^2 }{S_\ep} s_{ab}^\ep \right)^2 
	\int  \PS{3}(p_r, p_s, K; p_a+p_b)\, \frac{s_{ab}}{\pi} 
    \lam^3 \calS_{\ti{i}\ti{k}}(r) \calS_{\ti{j}\ti{\ell}}(s)\,,
\nonumber
\\
\left[\IcS{g g}{(0,0)}(\lam;\ep)\right]^{(i,k)} = &
	\left( \frac{(4\pi)^2 }{S_\ep} s_{ab}^\ep \right)^2 
	\int  \PS{3}(p_r, p_s, K; p_a+p_b)\, \frac{s_{ab}}{\pi} 
    \lam^3 \calS_{\ti{i}\ti{k}}(r,s)\,,
\label{eq:ISrs0ggik}
\\
\left[\IcS{q \qb}{(0,0)}(\lam;\ep)\right]^{(i,k)} = &
	\left( \frac{(4\pi)^2 }{S_\ep} s_{ab}^\ep \right)^2 
	\int  \PS{3}(p_r, p_s, K; p_a+p_b)\, \frac{s_{ab}}{\pi} 
    \lam^3
\nt\\ &\times
	\frac1{s_{rs}^2}
	\left(
	\frac{s_{\ti{i}r} s_{\ti{k}s} + s_{\ti{i}s} s_{\ti{k}r} 
	- s_{\ti{i}\ti{k}} s_{rs}}{s_{\ti{i}(rs)} s_{\ti{k}(rs)}}
	- \frac{s_{\ti{i}r}s_{\ti{i}s}}{s_{\ti{i}(rs)}^2}
	- \frac{s_{\ti{k}r}s_{\ti{k}s}}{s_{\ti{k}(rs)}^2}
	\right) \,.
\nonumber
\eal
Here $i,j,k,l$ denote (not necessarily distinct) indices of hard external momenta. For color-singlet production, we only need to evaluate these integrals for  $i,j,k,l\in I =\{a,b\}$, because the only hard partons are the two incoming ones. These subtraction terms are defined using the double-soft momentum mapping which scales both initial-state momenta with the same momentum factor, denoted by $\lam$,
\beq
\ti{p}_a = \lam p_a
\qquad\mbox{and}\qquad
\ti{p}_b = \lam p_b\,.
\label{eq:doublesoftmap}
\eeq
Tildes denote the images of momenta under the double-soft map. We also used the fact that for double-soft limits, the integration measure $\PS{\rm{sing}}$ from eq.~\eqref{eq:PSfact} is simply the three-body phase space measure $\PS{3}(p_r, p_s, K; p_a+p_b)$ from eq.~\eqref{eq:PS3} for massless momenta $p_r^\mu$ and $p_s^\mu$ and the massive momentum $K^\mu$ with $K^2 = \lam^2 s_{ab}$.
We recall that in our notation $s_{ij}$ denotes twice the dot-product of the momenta, while the indices in parentheses indicate that the corresponding momenta are summed. Moreover, the indices of mapped momenta inherit the tilde notation of the mapped set in subscripts, e.g.,
\beq
s_{ij} = 2p_i \cdot p_j\,,
\qquad
s_{i(jk)} = 2 p_i \cdot (p_j+p_k)\,,
\qquad
s_{\ti{i}j} = 2\ti{p}_i \cdot p_j\,.
\eeq
Furthermore, $\calS_{\ti{i}\ti{k}}(r)$ and $\calS_{\ti{j}\ti{\ell}}(s)$ are the usual soft eikonal functions written in terms of mapped hard momenta,
\beq
\calS_{\ti{i}\ti{k}}(r) 
    = \frac{2 s_{\ti{i}\ti{k}}}{s_{\ti{i}r} s_{\ti{k}r}}\,,
\qquad
\calS_{\ti{j}\ti{\ell}}(s) 
    = \frac{2 s_{\ti{j}\ti{\ell}}}{s_{\ti{j}s} s_{\ti{\ell}s}}\,,
\qquad i,k,j,\ell \in I\,,
\label{eq:eikfact-2}
\eeq 
while the non-abelian two-gluon soft function in eq.~\eqref{eq:ISrs0ggik} is given by 
\beq
\calS_{\ti{i}\ti{k}}(r,s) = 
	\calS_{\ti{i}\ti{k}}^{(\mathrm{s.o.})}(r,s)
	+ 4 \frac{s_{\ti{i}r} s_{\ti{k}s} + s_{\ti{i}s} s_{\ti{k}r}}
	{s_{\ti{i}(rs)} s_{\ti{k}(rs)}}
	\left[\frac{1-\ep}{s_{rs}^2} 
	- \frac18 \calS_{\ti{i}\ti{k}}^{(\mathrm{s.o.})}(r,s)\right]
	- \frac{8s_{\ti{i}\ti{k}}}{s_{rs}s_{\ti{i}(rs)}s_{\ti{k}(rs)}}
    \,.
\label{eq:NABsoft}
\eeq
Here 
\beq
\calS_{\ti{i}\ti{k}}^{(\mathrm{s.o.})}(r,s) = 
	\calS_{\ti{i}\ti{k}}(s)\Big(
	\calS_{\ti{i}s}(r)
	+ \calS_{\ti{k}s}(r)
	- \calS_{\ti{i}\ti{k}}(r)\Big)
\eeq
gives the form of $\calS_{\ti{i}\ti{k}}(r,s)$ in the strongly-ordered limit where gluon $s$ is much softer than gluon $r$. Note that for $i=k$, eq.~\eqref{eq:NABsoft} does not vanish, and we have
\beq
\calS_{\ti{i}\ti{i}}(r,s) 
    = 8 \frac{s_{\ti{i}r}s_{\ti{i}s}}{s_{\ti{i}(rs)}^2} 
    \frac{1-\ep}{s_{rs}^2}\,.
\eeq

To evaluate the integrals in eq.~\eqref{eq:ISrs0ggik}, we use reverse unitarity~\cite{Anastasiou:2002yz,Anastasiou:2003yy}, which allows us to interpret the three-particle phase space integrals as two-loop integrals with cut propagators, i.e., with propagators replaced by on-shell $\delta$-functions. As a consequence, we may use techniques developed for the computation of multi-loop integrals and apply them to evaluate our phase space integrals. 

As a starting point, all terms in eq.~\eqref{eq:ISrs0ggik} must be sorted into integral families. In order to identify these families, we recall that for color-singlet production, $i,j,k,l \in\{ a,b\}$. Moreover, it is straightforward to check that all integrands are degree-zero homogeneous functions of $\ti{p}_a$ and $\ti{p}_b$, which are related to $p_a$ and $p_b$ by a simple rescaling, see eq.~\eqref{eq:doublesoftmap}. Hence, we can simply drop the tildes in eq.~\eqref{eq:ISrs0ggik}. Our families thus involve integrals with two `loop' momenta, $p_r$ and $p_s$, and two external momenta $p_a$ and $p_b$, and they contain 7 independent propagators. 

Due to the constraint imposed by the mass-shell condition for $K$,
\beq\label{eq:K-mass-shell}
(K^2 - \lam^2 s_{ab}) = [(p_a+p_b-p_r-p_s)^2 - \lam^2 s_{ab}] = 0\,,
\eeq
our integrands contain terms whose denominators are not all linearly independent. Such terms must be reduced first via algebraic manipulations. To give a flavor of how one can proceed, consider the following term from eq.~\eqref{eq:ISrs0ggik},
\beq
\frac{s_{ar} s_{bs}}{s_{a(rs)}s_{b(rs)}s_{rs}^2}\,.
\label{eq:softterm}
\eeq
Clearly, the three factors in the denominator are not linearly independent, since the mass-shell condition in eq.~\eqref{eq:K-mass-shell} implies
\beq
s_{r(ab)} + s_{s(ab)} - s_{rs} - (1-\lam^2)s_{ab} = 0\,.
\label{eq:Srsconstraint}
\eeq
In order to reduce the expression in eq.~\eqref{eq:softterm} to a form with independent denominators, we can write this constraint as
\beq
1 = \frac{s_{r(ab)} + s_{s(ab)} - s_{rs}}{(1-\lam^2)s_{ab}}\,,
\label{eq:softone}
\eeq
and multiply eq.~\eqref{eq:softterm} by 1 in this form. This gives
\beq
\frac{s_{ar} s_{bs}}{s_{a(rs)} s_{b(rs)} s_{rs}^2} = 
\frac{s_{ar} s_{bs}}{(1-\lam^2)s_{ab}} \left[
\frac{1}{s_{a(rs)} s_{rs}^2} + \frac{1}{s_{b(rs)} s_{rs}^2} - \frac{1}{s_{a(rs)} s_{b(rs)} s_{rs}}
\right]\,.
\label{eq:Srsalg1}
\eeq
The first two terms on the right-hand side of eq.~\eqref{eq:Srsalg1} now contain only linearly-independent factors, while the last term requires that we multiply once more by 1 in the form of eq.~\eqref{eq:softone},
\beq
\bsp
\frac{s_{ar} s_{bs}}{s_{a(rs)} s_{b(rs)} s_{rs}^2} &= 
\frac{s_{ar} s_{bs}}{(1-\lam^2)s_{ab}} \left[
\frac{1}{s_{a(rs)} s_{rs}^2} + \frac{1}{s_{b(rs)} s_{rs}^2} \right.
\\& \left.
- \frac{1}{(1-\lam^2)s_{ab}} \left(\frac{1}{s_{a(rs)} s_{rs}} + \frac{1}{s_{b(rs)} s_{rs}} - \frac{1}{s_{a(rs)} s_{b(rs)}}
\right)
\right]\,.
\esp
\label{eq:Srsalg2}
\eeq
This finally brings eq.~\eqref{eq:softterm} into a form where all factors in each term are linearly independent. We will need to perform similar manipulations on the integrands of the rest of the integrated counterterms.\footnote{Although fairly obvious, we point out that these algebraic manipulations, and hence the set of families, are not unique.} 

After these algebraic steps (as well as exploiting the $r\leftrightarrow s$ symmetry of the integration measure) we observe that the integrals in eq.~\eqref{eq:ISrs0ggik} can be written as a linear combination of integrals from the following three families:
\bal
G_1(n_1,n_2,n_3,n_4) 
&= \int \dd \phi_3 \frac{1}{s_{rs}^{n_1}(s_{ar}+s_{as})^{n_2}s_{ar}^{n_3}s_{bs}^{n_4}}\,,
\nt \\
G_2(n_1,n_2,n_3,n_4) 
&= \int \dd \phi_3 \frac{1}{(s_{ar}+s_{as})^{n_1}(s_{br}+s_{bs})^{n_2}s_{ar}^{n_3}s_{bs}^{n_4}}\,,
\nt \\
G_3(n_1,n_2,n_3,n_4) 
&= \int \dd \phi_3 \frac{1}{s_{ar}^{n_1}s_{br}^{n_2}s_{as}^{n_3}s_{bs}^{n_4}}
\label{eq:Srs-topos}
\,,
\eal
where the $n_i$ are integers. Using IBP identities~\cite{Tkachov:1981wb,Chetyrkin:1981qh}, we may express every member of such a family in terms of a linear combination of basis integrals, typically called {\textit{master integrals}} (MIs).\footnote{It is known that the number of MIs is always finite~\cite{smirnov2010numbermasterintegralsfinite,Bitoun:2017nre}.} We have performed the IBP reduction of the three families in eq.~\eqref{eq:Srs-topos} using \texttt{Kira}~\cite{Maierhofer:2017gsa,Klappert:2020nbg}. In order to interpret the resulting MIs as phase space integrals, we chose a basis such that all MIs include each cut propagator (with exponent 1) in the denominator. 
The sets of MIs for the different families are not disjoint, and we find that we can express the integrated soft counterterms in terms of just six phase space MIs,
\bal
G_1(0, 0, 0, 0)\,, && 
G_1(-1, 0, 0, 0)\,, &&
G_1(0, 1, 0, 1)\,, &&
G_1(1, 0, 1, 1)\,, &&
G_2(1, 1, 1, 1)\,, &&
G_3(1, 1, 1, 1)\,.
\eal

We evaluate the MIs using the method of differential equations~\cite{kotikov1991differential,Kotikov:1991pm,remiddi1997differential,Gehrmann:1999as,henn2013multiloop}. Our integrals depend on the convolution parameter $\lam$ as well as on the external kinematics through the invariant $s_{ab}$,\footnote{Beyond the color-singlet case, the dependence on external kinematics will be more elaborate.} which can only appear as an overall factor with an exponent fixed by dimensional analysis. Thus, we only need to concern ourselves with computing the $\lam$ dependence. It turns out that it is most straightforward to consider the differential equations in terms of the variable $\lam^2$. The obtained sets of first-order linear differential equations can be put into dlog-form~\cite{henn2013multiloop} using \texttt{CANONICA}~\cite{Meyer:2016slj,Meyer:2017joq}, with the very simple set of letters $\{\lam^2,1-\lam^2\}$.
The $\eps$-expansion of the solutions  can thus be expressed in terms of harmonic polylogarithms (HPLs)~\cite{Remiddi:1999ew}. We point out that in order to compute the integrated counterterms up to finite terms (in $\eps$), the MIs must be computed up to weight three. In our computations, we made heavy use of the \texttt{PolyLogTools}~\cite{Duhr:2019tlz} and \texttt{HPL}~\cite{Maitre:2005uu,Maitre:2007kp} packages. 

The initial conditions can be fixed by considering the $\lam\to 0$ limit. Specifically, we derive parametric representations of our MIs based on angle and energy variables, similar in spirit to ref.~\cite{Fekeshazy:2025ktp}. Then, we compute the expansion of our integrals around $\lam = 0$ up to finite pieces using the method of regions~\cite{Beneke:1997zp,Smirnov:2002pj}, as implemented in the \texttt{asy2.m} package~\cite{Pak:2010pt,Jantzen:2012mw}. In this way we obtain the boundary constants\footnote{To be precise, these expansions can also involve powers of $\ln \lam$ in addition to constant terms.} as parametric integrals that are subsequently expanded in $\eps$ to the required order and evaluated using the techniques of ref.~\cite{Fekeshazy:2025ktp}. We note that at intermediate stages, MPLs~\cite{Goncharov:1998kja} with algebraic numbers as arguments appear. Nevertheless, the final results can always be expressed in terms of rational numbers and the zeta values $\zeta(2)$ and $\zeta(3)$.

Finally, as explained in section~\ref{ssec:distexp}, we must evaluate the $\lam\to 1$ limit of the integrated counterterms 
$\bom{L}_\lam [\mathrm{S}^{(0,0)}_{rs}(\lam;\eps)]$ (as well as their integrated versions $[\bom{L}_\lam] [\mathrm{S}^{(0,0)}_{rs}(\lam;\eps)]$) that enter via eq.~\eqref{eq:CTdistsoft}. This is done very similarly to how the initial conditions are obtained, but the expansion must now be performed around $\lam = 1$. Note that, when applying the method of regions, only regions which actually contribute to a pole at $\lam=1$ must be retained. Once more, intermediate expressions involve MPLs at algebraic arguments, but the final results take the form
\bal
\bom{L}_\lam [\mathrm{S}^{(0,0)}_{rs}(\lam;\eps)] = (1-\lam)^{-1-4\eps} g(\eps)\,,
\label{eq:LlamSrs}
\eal
where the $g(\eps)$ have $\eps$-poles up to third order for $r$ and $s$ both gluons, and up to second order for $r$ and $s$ a same-flavor quark-antiquark pair. These functions must be computed up to $\Oe{1}$, and we find that to this order they involve only rational numbers and the transcendental constants $\pi$, $\ln 2$ and $\zeta(3)$. Obtaining $[\bom{L}_\lam] [\mathrm{S}^{(0,0)}_{rs}(\lam;\eps)]$ by integrating eq.~\eqref{eq:LlamSrs} over $\lam$ from zero to one is trivial, but it increases the order of the highest $\eps$-pole by one. Then in order to obtain the correct finite part, the $\Oe{1}$ parts of the $g(\eps)$ functions have to be computed.

To finish this section, we note that the parametric representations of the MIs can also be used to perform a numerical check of our results. The $\eps$-poles are first resolved with an in-house \texttt{Mathematica} code for sector decomposition~\cite{Binoth:2000ps}, then the resulting finite integral representations of the coefficients of the $\varepsilon$-expansion are integrated numerically. In all cases we find agreement up to the precision of the numerical integration. Similar numerical checks have been performed for all other counterterms discussed in this paper.

\subsection{\texorpdfstring{Integration of $\mathcal{C}_{ars}^{IFF}\mathcal{S}_{rs}^{(0,0)}$}{Integration of CarsIFFSrs00}}
\label{ssec:CarsSrs}

The form of the integrated counterterm was derived in ref.~\cite{DelDuca:2025yph},
\beq
\bsp
\left[\IcC{ars}{IFF}\IcS{rs}{(0,0)}(\lam;\ep)\right] &= 
	\left( \frac{(4\pi)^2 }{S_\ep} s_{ab}^\ep \right)^2 
	\int \PS{3}(p_r, p_s, K; p_a+p_b)\, \frac{s_{ab}}{\pi} \lam^3
\\ &\times
	C_{ars}^{IFF}\!S_{rs}^{(0)}(x_{\ti{a},rs}, x_{r,\ti{a}}, 
    x_{s,\ti{a}}, s_{\ti{a}r}, s_{\ti{a}s}, s_{rs};\ep)
	\bT_a^2\,.
\esp
\label{eq:ICarsIFFSrs00}
\eeq
Note that here $C_{ars}^{IFF}\!S_{rs}^{(0)}$ denotes the kinematic function of invariants and momentum fractions that arises when one computes the triple collinear limit of the double-soft factorization formula~\cite{Somogyi:2005xz,DelDuca:2025yph}, and not the unintegrated subtraction term $\mathcal{C}_{ars}^{IFF}\mathcal{S}_{rs}^{(0,0)}$ itself. It depends on the flavors of partons $r$ and $s$: for $r$ and $s$ both gluons, we have
\beq
\bsp
&
C_{a r_g s_g}^{IFF}\!S_{r_g s_g}^{(0)}
(x_{\ti{a},rs}, x_{r,\ti{a}}, x_{s,\ti{a}}, s_{\ti{a}r}, 
s_{\ti{a}s}, s_{rs};\ep) =
	\bT_a^2 
	\frac{4}{s_{\ti{a}r} s_{\ti{a}s} x_{r,\ti{a}} x_{s,\ti{a}}}
\\&\qquad
	+ \CA \bigg[
	\frac{(1 - \ep)}{s_{\ti{a}(rs)} s_{rs}} 
	\frac{(s_{\ti{a}r} x_{s,\ti{a}} - s_{\ti{a}s} x_{r,\ti{a}})^2}
	{s_{\ti{a}(rs)} s_{rs} (x_{r,\ti{a}} + x_{s,\ti{a}})^2}
	- \frac{1}{s_{\ti{a}(rs)} s_{rs}} 
	\bigg(\frac{4}{x_{r,\ti{a}} + x_{s,\ti{a}}} 
    - \frac{1}{x_{r,\ti{a}}}\bigg)
\\& \qquad\qquad\quad
	- \frac{1}{s_{\ti{a}(rs)} s_{\ti{a}r}} 
	\frac{2}{x_{r,\ti{a}} (x_{r,\ti{a}} + x_{s,\ti{a}}) }
	- \frac{1}{s_{\ti{a}(rs)} s_{\ti{a}s}}
	\frac{1}{x_{r,\ti{a}} (x_{r,\ti{a}} + x_{s,\ti{a}})} 
\\& \qquad\qquad\quad
	+ \frac{1}{s_{\ti{a}r} s_{rs}} 
	\bigg(\frac{1}{x_{s,\ti{a}}} 
		+ \frac{1}{x_{r,\ti{a}} + x_{s,\ti{a}}}\bigg)
	+ (r \leftrightarrow s)\bigg] \,, 
\esp
\label{eq:CarsIFFSrs0gg} 
\eeq
while for a same-flavor quark-antiquark pair we find
\beq
\bsp
&
C_{a r_q s_\qb}^{IFF}\!S_{r_q s_\qb}^{(0)}
(x_{\ti{a},rs}, x_{r,\ti{a}}, x_{s,\ti{a}}, s_{\ti{a}r}, 
s_{\ti{a}s}, s_{rs};\ep) 
\\&\qquad
= 
	\TR
	\frac{2}{s_{\ti{a}(rs)} s_{rs}} \bigg[
	\frac{1}{x_{r,\ti{a}} + x_{s,\ti{a}}}
	- \frac{(s_{\ti{a}r} x_{s,\ti{a}} 
    - s_{\ti{a}s} x_{r,\ti{a}})^2}
	{s_{\ti{a}(rs)} s_{rs} (x_{r,\ti{a}} + x_{s,\ti{a}})^2}
    \bigg]\,.
\esp
\label{eq:CarsIFFSrs0qq}
\eeq
The momentum fractions $x_{\ti{a},rs}$, $x_{r,\ti{a}}$ and 
$x_{s,\ti{a}}$ are given by
\beq
x_{r,\ti{a}} = \frac{s_{r(ab)}}{s_{\ti{a}(ab)}}
\qquad\mbox{and}\qquad
x_{s,\ti{a}} = \frac{s_{s(ab)}}{s_{\ti{a}(ab)}}\,.
\eeq
The integrands are again degree-zero homogeneous functions of $\ti{p}_a$. Thus, we can simply replace $\ti{p}_a$ by $p_a$.

We again evaluate the integral in eq.~\eqref{eq:ICarsIFFSrs00} using reverse unitarity. We begin by identifying integral families, which requires us to write the integrand in a form where all terms are built from linearly-independent factors. This involves performing algebraic manipulations similar to those in eqs.~\eqref{eq:Srsalg1} and~\eqref{eq:Srsalg2}. We also exploit the $r \leftrightarrow s$ symmetry of the integration measure in order to relate various terms. As an example, consider the following three structures, which all appear in eq.~\eqref{eq:CarsIFFSrs0gg},
\beq
\frac{1}{s_{ar} s_{as} x_{r,a} x_{s,a}}\,,\quad
\frac{1}{s_{a(rs)} s_{ar} x_{r,a} (x_{r,a}+x_{s,a})}\,,\quad
\frac{1}{s_{a(rs)} s_{as} x_{r,a} (x_{r,a}+x_{s,a})}
\label{eq:CarsSrslist}
\,.
\eeq
We can derive a relation between the integrals of these three expressions as follows: We start by performing a partial-fraction decomposition on the first term, and we write
\beq
\bsp
\frac{1}{s_{ar} s_{as} x_{r,a} x_{s,a}} &= 
\frac{1}{s_{a(rs)} s_{ar} x_{r,a} (x_{r,a}+x_{s,a})}
+\frac{1}{s_{a(rs)} s_{as} x_{r,a} (x_{r,a}+x_{s,a})}
\\
&+\frac{1}{s_{a(rs)} s_{ar} x_{s,a} (x_{r,a}+x_{s,a})}
+\frac{1}{s_{a(rs)} s_{as} x_{s,a} (x_{r,a}+x_{s,a})}\,.
\esp
\eeq
Since the integration measure $\PS{3}(p_r, p_s, K; p_a+p_b)$ is symmetric in $r$ and $s$, the integrals of the first and fourth terms, as well as of the second and third, are equal. Hence,
\beq
\int \dd\phi_3 \frac{1}{s_{ar} s_{as} x_{r,a} x_{s,a}} = 
\int \dd\phi_3 \frac{2}{s_{a(rs)} s_{ar} x_{r,a} (x_{r,a}+x_{s,a})}
+\int \dd\phi_3 \frac{2}{s_{a(rs)} s_{as} x_{r,a} (x_{r,a}+x_{s,a})}\,.
\eeq
In practice, we used this relation to express the last term in eq.~\eqref{eq:CarsSrslist} in terms of the first two. In this way, we find that we can express eq.~\eqref{eq:ICarsIFFSrs00} as a linear combination of integrals from the following integral families
\bal
F_1(n_1,n_2,n_3,n_4) &= \int \dd \phi_3 \frac{1}{s_{ar}^{n_1}s_{as}^{n_2} (s_{ar}+s_{br})^{n_3} (s_{as}+s_{bs})^{n_4}}\,,
\nt \\
F_2(n_1,n_2,n_3,n_4) &= \int \dd \phi_3 \frac{1}{s_{ar}^{n_1}(s_{ar}+s_{as})^{n_2}(s_{ar}+s_{br})^{n_3}(s_{ar}+s_{as}+s_{br}+s_{bs})^{n_4}}\,,
\nt \\
F_3(n_1,n_2,n_3,n_4) &= \int \dd \phi_3 \frac{1}{(s_{ar}+s_{as})^{n_1}(s_{ar}+s_{br})^{n_2}s_{rs}^{n_3}s_{as}^{n_4}}
\label{eq:CarsSrs-topos}
\,,
\eal
where the $n_i$ are integers.
Performing the IBP reduction of these families, we find that we can express the integrated counterterm in terms of the following set of 8 phase space MIs,
\bal\nonumber
&& F_1(0, 0, 0, 0)\,, 
&& F_1(-1, 0, 0, 0)\,, 
&& F_1(0, 1, 1, 0)\,, 
&& F_1(1, 1, 1, 1)\,, 
\\
&& F_2(0, 1, 1, 0)\,,
&& F_2(-1, 1, 1, 0)\,,
&& F_3(1, 1, -1, 0)\,,
&& F_3(1, 1, 1, 1)\,.
\label{eq:Srs-MIs}
\eal

The MIs are evaluated by solving the differential equations for their $\lam^2$ dependence. For the families $F_1$ and $F_2$, the differential equations can be put in dlog-form using \texttt{CANONICA}. The set of letters is $\{\lam^2, 1-\lam^2\}$.
Hence, the $\eps$-expansion of the solutions can be expressed with HPLs. The system of differential equations for family $F_3$ involves the algebraic expression $\sqrt{1-\lam^2}$, and hence \texttt{CANONICA} cannot be applied directly. However, if we first rationalize this root with the simple transformation $\lam^2\to 1-x^2$, we can once again employ \texttt{CANONICA} to find a basis of MIs where the differential equations take a dlog-form. We find that the set of letters is $\{x, 1-x, 1+x\}$,
so the solutions can still be written in terms of HPLs in the variable $x$. In order to obtain the integrated counterterms up to finite terms in $\eps$, the MIs must be computed up to weight 3. Nevertheless, as we will see below, knowing the full solutions up to weight 4 allows us to compute also the $\lam\to 1$ limits of the integrated counterterms $\bom{L}_\lam [\mathrm{C}_{ars}^{IFF} \mathrm{S}^{(0,0)}_{rs}(\lam;\eps)]$, as well as their integrated versions $[\bom{L}_\lam][\mathrm{C}_{ars}^{IFF} \mathrm{S}^{(0,0)}_{rs}(\lam;\eps)]$, more or less trivially. Hence, in this case, we have computed all MIs fully up to weight 4.

The computation of initial conditions follows the discussion in section~\ref{ssec:Srs}. We construct parametric integral representations of the MIs and use the method of regions to expand them around $\lam=0$ up to finite pieces.\footnote{For certain integrals, e.g., $F_1(1,1,1,1)$, the $\lam\to 0$ limit can be taken trivially by setting $\lam=0$ in the parametric representation.} For most MIs, the resulting integrals can be computed with the method of sector decomposition \cite{Binoth:2000ps,Heinrich:2008si} using an in-house code. However, for some integrals (e.g., $F_2(1,1,1,1)$) the Mellin--Barnes method~\cite{Smirnov:1999gc,Tausk:1999vh,Czakon:2005rk,Somogyi:2011ir,Dubovyk:2022obc} proves more useful and was hence employed.

Finally, the $\lam \to 1$ limit $\bom{L}_\lam [\mathrm{C}_{ars}^{IFF} \mathrm{S}^{(0,0)}_{rs}(\lam;\eps)]$ was computed as follows. Using the parametric integral representations and the method of regions, one can show that around $\lam=1$, all MIs behave as
\beq
F(\lam,\eps) = (1-\lam)^{n-4\eps} F_{\rm{reg.}}(\lam,\eps)\,,
\eeq
where $F$ could be any of the MIs in eq.~\eqref{eq:Srs-MIs}, $n$ is an integer (that depends on the MI under consideration) in the range $-1$ to $+4$, and $F_{\rm{reg.}}$ is a function that has a Taylor expansion around $\lam = 1$. Hence, the $\eps$-expansion of $F_{\rm{reg.}}(1,\eps)$ can be computed by simply expanding $(1-\lam)^{-n+4\eps} F(\lam,\eps)$ in $\eps$ to the required order and then setting $\lam=1$.\footnote{The $\eps$-expansion of $f(\lam,\eps)$ involves HPLs and one must be somewhat careful with simply setting $\lam=1$. In practice, we used the routines of \texttt{PolyLogTools} to perform an expansion of the expressions to 0th order around $\lam=1$.} This procedure avoids having to explicitly evaluate the parametric integrals delivered by the method of regions. However, as anticipated above, it requires that the full solutions are known completely to weight 4. Knowing the limiting behavior of all MIs then allows us to build $\bom{L}_\lam [\mathrm{C}_{ars}^{IFF} \mathrm{S}^{(0,0)}_{rs}(\lam;\eps)]$, which has a functional form identical to that for the double-soft counterterm in eq.~\eqref{eq:LlamSrs},
\bal
\bom{L}_\lam [\mathrm{C}_{ars}^{IFF} \mathrm{S}^{(0,0)}_{rs}(\lam;\eps)] = (1-\lam)^{-1-4\eps} f(\eps)\,,
\label{eq:LlamCarsSrs}
\eal
where the $f(\eps)$ have $\eps$-poles up to third order for $r$ and $s$ both gluons, and up to second order for $r$ and $s$ a same-flavor quark-antiquark pair. As before, these functions must be computed up to $\Oe{1}$, since after integrating over $\lam$ we pick up an additional pole in $\eps$. The required $\Oe{1}$ parts can be at most weight 4, thus the need to evaluate all MIs up to this weight. We note that up to weight 4, the $f(\eps)$ involve only rational numbers and the transcendental constants $\pi$, $\ln 2$ and $\zeta(3)$.

\subsection{\texorpdfstring{Integration of $\mathcal{C}_{ar,bs}^{IF,IF}\mathcal{S}_{rs}^{(0,0)}$}{Integration of CarbsIFIFSrs00}}
\label{ssec:CarbsSrs}

The integrated counterterm reads~\cite{DelDuca:2025yph}
\beq
\left[\IcC{ar,bs}{IF,IF}\IcS{rs}{(0,0)}(\lam;\ep)\right] = 
	\left( \frac{(4\pi)^2 }{S_\ep} s_{ab}^\ep \right)^2 
	\int \PS{3}(p_r, p_s, K; p_a+p_b)\, \frac{s_{ab}}{\pi} \lam^3
	\frac{2}{s_{\ti{a}r} x_{r,\ti{a}}} \bT_a^2
	\frac{2}{s_{\ti{b}s} x_{s,\ti{b}}} \bT_b^2\,,
\label{eq:ICarbsIFIFSrs00}
\eeq
where the momentum fractions $x_{r,\ti{a}}$ and 
$x_{s,\ti{b}}$ are
\beq
x_{r,\ti{a}} = \frac{s_{r(ab)}}{s_{\ti{a}(ab)}}
\qquad\mbox{and}\qquad
x_{s,\ti{b}} = \frac{s_{s(ab)}}{s_{\ti{b}(ab)}}\,.
\eeq
As before, $\ti{p}_a$ and $\ti{p}_b$ can be replaced by $p_a$ and $p_b$, since the integrand is a degree-zero homogeneous function in both of these momenta. Moreover, the integrand is already in a form where all factors are linearly independent. Thus, there is no need to perform any algebraic manipulation and we can immediately identify the single integral family for this counterterm,
\beq
H_1(n_1,n_2,n_3,n_4) = \int \dd \phi_3 \frac{1}{s_{ar}^{n_1}(s_{ar}+s_{br})^{n_2}s_{bs}^{n_3}(s_{as}+s_{bs})^{n_4}}\,.
\eeq
Performing the IBP reduction, we find that this family has 5 MIs, 
\bal
H_1(0, 0, 0, 0)\,, && 
H_1(-1, 0, 0, 0)\,, &&
H_1(0, 1, 1, 0)\,, &&
H_1(1, 0, 1, 0)\,, &&
H_1(1, 1, 1, 1)\,,
\label{eq:CarbsSrs-MIs}
\eal
although the integrated counterterm itself can be expressed in terms of the single phase space MI $H_1(1, 1, 1, 1)$. The system of differential equations for the $\lam^2$ dependence of MIs in this family can be brought into canonical dlog-form using \texttt{CANONICA}, and we again find the simple set of letters $\{\lam^2, 1-\lam^2\}$.
Hence, the MIs can again be expressed in terms of HPLs and we have computed the solutions fully up to weight 4.

The computation of the initial conditions is very similar to those for the families discussed in section~\ref{ssec:CarsSrs}. In particular, we again make extensive use of the Mellin--Barnes method. The limit $\lam \to 1$ of the integrated subtraction term $\bom{L}_\lam [\mathrm{C}_{ar,bs}^{IF,IF} \mathrm{S}^{(0,0)}_{rs}(\lam;\eps)]$ (and also of its integrated version $[\bom{L}_\lam] [\mathrm{C}_{ar,bs}^{IF,IF} \mathrm{S}^{(0,0)}_{rs}(\lam;\eps)]$) was evaluated in the same way as discussed in section~\ref{ssec:CarsSrs}. In particular, using the method of regions, we see that around $\lam=1$ the single relevant MI behaves as
\beq
H_1(1,1,1,1) = (1-\lam)^{-1-4\eps} H_{\rm{reg.}}(\lam,\eps)\,,
\eeq
where $H_{\rm{reg.}}(\lam,\eps)$ can be Taylor-expanded around $\lam=1$. Computing $H_{\rm{reg.}}(1,\eps)$ as described in section~\ref{ssec:CarsSrs}, we find
\bal
\bom{L}_\lam [\mathrm{C}_{ar,bs}^{IF,IF} \mathrm{S}^{(0,0)}_{rs}(\lam;\eps)] = (1-\lam)^{-1-4\eps} h(\eps)\,,
\label{eq:LlamCarbsSrs}
\eal
where $h(\eps)$ has up to $1/\eps^3$ poles and its $\eps$-expansion up to $\Oe{1}$ involves only rational numbers and the transcendental constants $\pi$, $\ln 2$ and $\zeta(3)$. Obtaining $[\bom{L}_\lam] [\mathrm{C}_{ar,bs}^{IF,IF} \mathrm{S}^{(0,0)}_{rs}(\lam;\eps)]$ from eq.~\eqref{eq:LlamCarbsSrs} is trivial.

\section{Integration of the collinear-type subtraction terms}
\label{sec:collinear-type}

We now turn our attention to the integration of the subtraction terms $\mathcal{C}_{ar,bs}^{IF,IF(0,0)}$ and $\mathcal{C}_{ars}^{IFF(0,0)}$.
Just like in the previous section, we classify the integrals into integral families, which we reduce to a set of phase space MIs using IBP identities. However, unlike in the previous cases, we do not primarily rely on differential equations to evaluate the MIs, but instead we compute them using direct integration techniques.

\subsection{\texorpdfstring{Integration of $\mathcal{C}_{ar,bs}^{IF,IF(0,0)}$}{Integration of CarbsIFIF00}}
\label{ssec:Carbs}

The integrated counterterm can be written as~\cite{DelDuca:2025yph}
\bal
\label{eq:ICarbs00IFIF-2}&
\left[\IcC{ar,bs}{IF,IF (0,0)}(\xi_a,\xi_b;\ep)\right] 
\\\nonumber& \qquad= 
	\left( \frac{(4\pi)^2 }{S_\ep} s_{ab}^\ep \right)^2
	\int \PS{3}(p_r,p_s,K;p_a+p_b) \,
	{\cal J}_{II,FF} \, 
    \delta[\xi_a(s_{ab}-s_{a(rs)}) - \xi_b(s_{ab}-s_{b(rs)})]
\\\nonumber&\qquad\times
    \xi_a \xi_b
	\frac{1}{x_{a,r} s_{ar}} \frac{1}{x_{b,s} s_{bs}}
	\frac{\omega(ar)}{\omega(a)} \frac{\omega(bs)}{\omega(b)}
	P_{(ar) r}^{(0)}(x_{a,r}; \ep)	
	P_{(bs) s}^{(0)}(x_{b,s}; \ep)
	{\cal F}(x_{a,r}x_{b,s},\xi_a\xi_b)\,.
\eal
Here the Jacobian for the initial-state double-collinear mapping reads
\beq
{\cal J}_{II,FF} = \frac{s_{ab}[\xi_a(s_{ab}-s_{a(rs)}) 
    + \xi_b(s_{ab}-s_{b(rs)})]}{2\pi}\,,
\label{eq:JIIFF}
\eeq
and $P_{(ar) r}^{(0)}$ and $P_{(bs) s}^{(0)}$ are the (azimuthally averaged) tree-level initial-final Altarelli-Parisi splitting functions. The momentum fractions are given by
\beq
x_{r,a} = \frac{s_{r(ab)}}{s_{a(ab)}}\,,
\quad
x_{a,r} = 1-x_{r,a}
\qquad\mbox{and}\qquad
x_{s,b} = \frac{s_{s(ab)}}{s_{b(ab)}}\,,
\quad
x_{b,s} = 1-x_{s,b}\,,
\eeq
and the $\omega$'s are defined in eq.~\eqref{eq:omega_def}. 
Finally, the function ${\cal F}$ is defined as
\beq
{\cal F}(x,y) =\left(\frac{x}{y}\right)^2\,.
\label{eq:Ffunc}
\eeq

In contrast to the double-soft-type integrated counterterms of the previous section, the integration measure $\PS{\rm{sing}}$ from eq.~\eqref{eq:PSfact} is not just an ordinary phase space measure, but instead it includes the additional delta function $\delta[\xi_a(s_{ab}-s_{a(rs)}) - \xi_b(s_{ab}-s_{b(rs)})]$. More precisely, here we have $\PS{\rm{sing}} = \PS{II,FF}$, where the latter is defined by~\cite{DelDuca:2025yph}
\beq
\PS{II,FF}(p_r, p_s, \xi_a, \xi_b) = 
\PS{3}(p_r,p_s,K;p_a+p_b)\, {\cal J}_{II,FF}\, 
\delta[\xi_a(s_{ab}-s_{a(rs)}) - \xi_b(s_{ab}-s_{b(rs)})]\,.
\eeq
The additional delta function then provides a new `cut denominator' when using reverse unitarity. We note that we are still dealing with two `loop' momenta, $p_r$ and $p_s$, and two external momenta, $p_a$ and $p_b$. Hence, our families still contain 7 independent propagators, though now four of those are cut. Moreover, the constraint imposed by the new delta function also has to be accounted for when identifying which factors of the integrand are linearly independent. This is done via algebraic manipulations similar to those discussed in section~\ref{ssec:Srs} and in appendix~\ref{App:topos}. We find that the integral in eq.~\eqref{eq:ICarbs00IFIF-2} can be expressed as a linear combination of integrals from the families
\bal
G_1(n_1,n_2,n_3) &= \int \PS{II,FF}\, \frac{1}{s_{ar}^{n_1} (s_{ab}-s_{as}-s_{bs})^{n_2} s_{bs}^{n_3}}\,,
\nt \\
G_2(n_1,n_2,n_3) &= \int \PS{II,FF}\, \frac{1}{s_{ar}^{n_1} (s_{ar}+s_{br})^{n_2} s_{bs}^{n_3}}\,,
\nt \\
G_3(n_1,n_2,n_3) &= \int \PS{II,FF}\, \frac{1}{s_{ar}^{n_1}(s_{ar}+s_{br})^{n_2} (s_{as}+s_{bs})^{n_3}}
\nt \\
G'_2(n_1,n_2,n_3) &= \int \PS{II,FF}\, \frac{1}{s_{bs}^{n_1}(s_{as}+s_{bs})^{n_2} s_{ar}^{n_3}}\,,
\nt \\
G'_3(n_1,n_2,n_3) &= \int \PS{II,FF}\, \frac{1}{s_{as}^{n_1}(s_{as}+s_{bs})^{n_2} (s_{ar}+s_{br})^{n_3}}
\label{eq:Carbs-topos}
\,.
\eal
Note that the families $G'_2$ and $G'_3$ are related to $G_2$ and $G_3$ by the exchange $(a\leftrightarrow b\,, r\leftrightarrow s)$. Thus any integral in these primed families can be obtained from the corresponding integral in the unprimed ones simply by exchanging $\xi_a$ and $\xi_b$ in the result. 

After IBP reduction, we find that we can express the integrated counterterm in terms of the following set of 13 phase space MIs for the families $G_1$, $G_2$ and $G_3$ (and the results for $G_2'$ and $G_3'$ are inferred by symmetry),\footnote{Some of these phase space integrals have been computed previously in refs.~\cite{Boughezal:2010mc,Gehrmann-DeRidder:2012too}.}

\beq
\setlength{\arraycolsep}{0.5em}
\begin{array}{lllll}
G_1(-1, 0, 0)\,, & 
G_1(0, 0, 0)\,, & 
G_1(0, 0, 1)\,, & 
G_1(1, 0, 0)\,, & 
G_1(1, 0, 1)\,, \\[0.25em]
G_2(-1, 1,-1)\,, & 
G_2(-1, 1, 0)\,, & 
G_2(0, 1,-1)\,, & 
G_2(0, 1, 0)\,, & 
G_2(0, 1, 1)\,, \\[0.25em]
G_2(1, 1, 1)\,, & 
G_3(1, 0, 1)\,, & 
G_3(1, 1, 1)\,.
\end{array}
\eeq

At this point we can again derive the system of differential equations satisfied by the MIs. We observe that the differential equations involve square roots depending on the two variables $(\xi_a,\xi_b)$. In particular, the three families involve the following square roots,
\bal\nonumber
&G_1\,:\quad \sqrt{1 + 4 \xi_a^2 + 4 \xi_a \xi_b}\,,
\\
&G_2\,:\quad\sqrt{\xi_a \xi_b (-1 + \xi_a^2 + \xi_a \xi_b)}\,,
\\
&G_3\,:\quad \sqrt{1 - \xi_a \xi_b}\,, 
    \sqrt{\xi_a \xi_b (-1 + \xi_a \xi_b + \xi_b^2)}\,.\nonumber
\eal
Thus, the derivation and the solution of systems of (canonical) differential equations in terms of MPLs is not straightforward. We therefore resort to an alternative solution strategy for integrated collinear-type counterterms, and we evaluate all MIs using direct integration techniques (see,~e.g., refs.~\cite{Brown:2008um,Anastasiou:2013srw,Bogner:2014mha,Ablinger:2014yaa,Panzer:2014caa,Fekeshazy:2025ktp,Kardos:2025klp}).

We start by adopting specific phase space parametrizations and write the MIs as parametric integrals. It turns out that in our case it is possible to perform all integrations directly (to the required order in $\eps$) using the strategies developed in refs.~\cite{Brown:2008um,Anastasiou:2013srw,Bogner:2014mha,Ablinger:2014yaa,Panzer:2014caa,Kardos:2025klp}, see also ref.~\cite{Fekeshazy:2025ktp} for a discussion of this approach adopted in the context of the iterated single-unresolved counterterms. In this way, we are able to solve all MIs analytically purely in terms of MPLs. For $\xi_a$ and $\xi_b$ generic, we find that the solutions can be expressed via MPLs of weight at most 2. The arguments involve algebraic expressions in $\xi_a$ and $\xi_b$, as well as explicitly complex arguments (e.g., $1+i\xi_a$ and similar). We have checked that our results satisfy the system of differential equations satisfied by the MIs. For the distributional expansions, we also need the limits where one or both of $(\xi_a, \xi_b)$ approach 1. In the limit where either $\xi_a$ or $\xi_b$ approach 1 (while the other one is generic), the solutions reduce to just classical polylogarithms of maximal weight 3 with rational arguments. Finally, if both $\xi_a\to 1$ and $\xi_b\to 1$, we find only simple logarithms (of polynomial arguments) and constants up to weight 4. Note that the $\xi_a\to 1$ and/or $\xi_b\to 1$ limits were once again computed using the method of regions and used to build the ingredients of the distributional expansion as explained in section~\ref{sec:intA2}.

\subsection{\texorpdfstring{Integration of $\mathcal{C}_{ars}^{IFF(0,0)}$}{Integration of CarsIFF00}}
\label{ssec:Cars}

The integrated counterterm can be written as~\cite{DelDuca:2025yph}
\beq
\bsp
&
\left[\IcC{ars}{IFF (0,0)}(\xi_a,\xi_b;\ep)\right] 
\\&\qquad
= 
	\left( \frac{(4\pi)^2 }{S_\ep} s_{ab}^\ep \right)^2
	\int \PS{3}(p_r,p_s,K;p_a+p_b)\,
	{\cal J}_{II,FF}\, 
    \delta[\xi_a(s_{ab}-s_{a(rs)}) - \xi_b(s_{ab}-s_{b(rs)})]
\\ &\qquad\times
	\frac{\xi_a \xi_b }{x_{a,rs} (s_{ar}+s_{as}-s_{rs})^2}
    \frac{\omega(ars)}{\omega(a)}
	P_{(ars) r s}^{(0)}(x_{a,rs}, x_{r,a}, x_{s,a}, s_{ar}, 
    s_{as}, s_{rs}; \ep) {\cal F}(x_{a,rs},\xi_a\xi_b)\,.
\esp
\label{eq:ICars00IFF-2}
\eeq
Here $P_{(ars) rs}^{(0)}$ is the (azimuthally averaged) tree-level initial-final-final Altarelli-Parisi splitting function. The momentum fractions are given by
\beq
x_{a,rs} = 1-x_{r,a}-x_{s,a}\,,
\qquad
x_{r,a} = \frac{s_{r(ab)}}{s_{a(ab)}}\,,
\qquad
x_{s,a} = \frac{s_{s(ab)}}{s_{a(ab)}}\,,
\eeq
the $\omega$'s are the averaging factors from eq.~\eqref{eq:omega_def}, and ${\cal F}$ was defined in eq.~\eqref{eq:Ffunc}.

Once more, we use algebraic manipulations such as those in appendix~\ref{App:topos} to decompose terms with linearly-dependent denominators. We also exploit the $r\leftrightarrow s$ symmetry of the integration measure in order to reduce the number of independent structures in the integrand. After these manipulations, we find that the integrals in eq.~\eqref{eq:ICars00IFF-2} can be expressed as a linear combination of integrals from the following families (with integers $n_i$):
\bal
    & F_1(n_1,n_2,n_3)=\int \PS{II,FF}\,  \frac{1}{s_{ar}^{n_1}(s_{ar}+s_{as})^{n_2}(s_{ab}-s_{ar}-s_{br})^{n_3}}\, , \nonumber \\
    & F_2(n_1,n_2,n_3)=\int \PS{II,FF}\,  \frac{1}{s_{ar}^{n_1}(s_{ar}+s_{as})^{n_2}(s_{ar}+s_{br})^{n_3}}\, , \nonumber \\
    & F_3(n_1,n_2,n_3)=\int \PS{II,FF}\,  \frac{1}{s_{ar}^{n_1}(s_{ab}-s_{ar}-s_{br})^{n_2}(s_{ar}+s_{as}-s_{ab})^{n_3}}\, , \nonumber \\
    & F_4(n_1,n_2,n_3)=\int \PS{II,FF}\,  \frac{1}{s_{ar}^{n1}(s_{ab}-s_{ar}-s_{br})^{n_2}(s_{ar}+s_{as}+s_{br}+s_{bs})^{n_3}}\, , \nonumber \\
    & F_5(n_1,n_2,n_3)=\int \PS{II,FF}\,  \frac{1}{s_{ar}^{n_1}(s_{ab}-s_{ar}-s_{br})^{n_2}(s_{ar}+s_{as}+s_{br}+s_{bs}-2s_{ab})^{n_3}}\, , \nonumber \\
    & F_6(n_1,n_2,n_3)=\int \PS{II,FF}\,  \frac{1}{s_{ar}^{n_1}(s_{ab}-s_{ar}-s_{br})^{n_2}(s_{ar}+s_{as}-s_{rs})^{n_3}}\, , \nonumber \\
    & F_7(n_1,n_2,n_3)=\int \PS{II,FF}\,  \frac{1}{s_{ar}^{n_1}(s_{ar}+s_{as}+s_{br}+s_{bs})^{n_2}(s_{ar}+s_{br})^{n_3}}\, , \nonumber \\
    & F_8(n_1,n_2,n_3)=\int \PS{II,FF}\,  \frac{1}{s_{ar}^{n_1}(s_{ar}+s_{as}-s_{rs})^{n_2}(s_{ar}+s_{br})^{n_3}}\, , \nonumber \\
    & F_9(n_1,n_2,n_3)=\int \PS{II,FF}\,  \frac{1}{s_{ar}^{n_1}s_{rs}^{n_2}(s_{ab}-s_{ar}-s_{br})^{n_3}}\, , \nonumber \\
    & F_{10}(n_1,n_2,n_3)=\int \PS{II,FF}\,  \frac{1}{s_{ar}^{n_1}s_{rs}^{n_2}(s_{ar}+s_{br})^{n_3}}\, , \nonumber \\
    & F_{11}(n_1,n_2,n_3)=\int \PS{II,FF}\,  \frac{1}{s_{as}^{n_1}(s_{ar}+s_{as})^{n_2}(s_{ab}-s_{ar}-s_{br})^{n_3}}\, , \nonumber \\
    & F_{12}(n_1,n_2,n_3)=\int \PS{II,FF}\,  \frac{1}{s_{as}^{n_1}(s_{ar}+s_{as})^{n_2}(s_{ar}+s_{br})^{n_3}}\, , \nonumber \\
    & F_{13}(n_1,n_2,n_3)=\int \PS{II,FF}\,  \frac{1}{s_{as}^{n_1}(s_{ab}-s_{ar}-s_{br})^{n_2}(s_{ar}+s_{as}-s_{ab})^{n_3}}\, , \nonumber \\
    & F_{14}(n_1,n_2,n_3)=\int \PS{II,FF}\,  \frac{1}{s_{as}^{n_1}(s_{ab}-s_{ar}-s_{br})^{n_2}(s_{ar}+s_{as}-s_{rs})^{n_3}}\, , \nonumber \\
    & F_{15}(n_1,n_2,n_3)=\int \PS{II,FF}\,  \frac{1}{s_{as}^{n_1}(s_{ar}+s_{br})^{n_2}s_{rs}^{n_3}}\, , \nonumber \\
    & F_{16}(n_1,n_2,n_3)=\int \PS{II,FF}\,  \frac{1}{s_{as}^{n_1}(s_{ar}+s_{as}+s_{br}+s_{bs})^{n_2}(s_{ar}+s_{br})^{n_3}}\, , \nonumber \\
    & F_{17}(n_1,n_2,n_3)=\int \PS{II,FF}\,  \frac{1}{s_{as}^{n_1}(s_{ar}+s_{as}-s_{rs})^{n_2}(s_{ar}+s_{br})^{n_3}}\, .
\eal
After IBP reduction, we can express the integrated counterterm in terms of the following set of 40 phase space MIs (notice that this list does not include integrals from the family $F_{10}$),\footnote{A few of these integrals have been computed previously in refs.~\cite{Boughezal:2010mc,Gehrmann-DeRidder:2012too}.}
\beq
\setlength{\arraycolsep}{0.5em}
\begin{array}{lllll}
G_1(-2, 1, 0)\,, & 
G_1(-1, 0, 0)\,, & 
G_1(-1, 1, 0)\,, & 
G_1(0, 0, 0)\,, & 
G_1(0, 1, -1)\,, \\[0.25em]
G_1(0, 1, 0)\,, & 
G_1(1, 0, 0)\,, & 
G_1(1, 1, 0)\,, & 
G_2(-1, 1, -1)\,, & 
G_2(-1, 1, 0)\,, \\[0.25em]
G_2(0, 1, -1)\,, & 
G_2(0, 1, 0)\,, & 
G_3(1, 0, 1)\,, & 
F_1(0, 1, 1)\,, & 
F_1(1, 1, 1)\,, \\[0.25em]
F_2(0, 1, 1)\,, & 
F_2(1, 1, 1)\,, & 
F_3(0, 0, 1)\,, & 
F_3(0, 1, 1)\,, & 
F_3(1, 1, 1)\,, \\[0.25em] 
F_4(0, 0, 1)\,, & 
F_4(0, 1, 1)\,, & 
F_4(1, 1, 1)\,, & 
F_5(0, 0, 1)\,, & 
F_5(0, 1, 1)\,, \\[0.25em]
F_5(1, 1, 1)\,, & 
F_6(0, 0, 1)\,, & 
F_6(0, 1, 1)\,, & 
F_7(0, 1, 1)\,, & 
F_7(1, 1, 1)\,, \\[0.25em] 
F_8(0, 1, 1)\,, & 
F_8(1, 1, 1)\,, & 
F_9(1, 1, 1)\,, & 
F_{11}(1, 1, 1)\,, & 
F_{12}(1, 1, 1)\,, \\[0.25em] 
F_{13}(1, 1, 1)\,, & 
F_{14}(1, 1, 1)\,, & 
F_{15}(1, 1, 1)\,, & 
F_{16}(1, 1, 1)\,, & 
F_{17}(1, 1, 1)\,. 
\end{array}
\eeq
Note that some of the MIs can be chosen to be identical to the MIs for the families $G_1$, $G_2$ and $G_3$ form the previous subsection.

In order to evaluate the MIs, we apply the same approach as for the integrated double-collinear counterterms in section~\ref{ssec:Carbs}. In particular, we were able to use direct integration to evaluate all MIs for generic values of $(\xi_a,\xi_b)$ in terms of MPLs of maximal weight 2 evaluated at algebraic arguments, including the following set of square roots  
\beq
\bsp
\bigg\{&
\sqrt{1 + 4\xi_a\xi_b + 4\xi_b^2}\,,
\sqrt{1 - 4\xi_a \xi_b} \,,
\sqrt{\xi_a \xi_b} \,,
\\&
\sqrt{\xi_a^2 + 2\xi_a \xi_b + \xi_b^2 - 4\xi_a \xi_b^3} \,,
\sqrt{\xi_b(-4 \xi_a + \xi_a^2 \xi_b + 2 \xi_a \xi_b^2 + \xi_b^3)}
\bigg\}\,.
\esp
\eeq
We checked that our results satisfy the system of differential equations obtained from the IBP reduction. We also used the method of regions to evaluate the integrals up to higher weight when either $\xi_a$ or $\xi_b$ (or both) approaches 1.

\section{\texorpdfstring{Construction of the $\bI_2^{(0)}$ insertion operator}{Construction of the I20 insertion operator}}
\label{sec:Iop}
All the integrated subtraction terms contributing to the different approximate cross sections can be combined into a single insertion operator with poles in $\varepsilon$~\cite{DelDuca:2024ovc}, which we denote as $\bI^{(0)}_{2}$ in this section. This operator acts on the Born-level cross section through a convolution over the parton momentum fractions and a summation over parton flavors. The integrated double-unresolved approximate cross section is then given as:
\bal
\label{eq:IntRRA2-IntRRA12}
\int_2 \dsiga{RR}{2}_{ab} &= \left(\bI^{(0)}_{2}(\ep) \otimes \dsig{B}\right)_{ab}\\
&=\, \int_0^1 \rd x_a\, \rd x_b\, f_{a/A}(x_a) f_{b/B}(x_b) \left[\int_0^1 \rd \eta_a\, \rd \eta_b\, \bI_{2;ac,bd}(\eta_a,\eta_b;\eps)\, \dsig{B}_{cd}(\eta_a x_a p_A,\eta_b x_b p_B)\right]\,.
\nonumber
\eal
This insertion operator can be cast in the form of a sum of two terms,
\beq
\bsp
    \bI^{(0)}_{2}(\ep) =\, \bI^{\mathrm{coll}}_{2}(\ep)+\bI^{\mathrm{soft}}_{2}(\ep)\,.
\esp
\eeq
For collinear-type contribution we have :

\beq
\bsp
    \left(\bI_{2}^{\mathrm{coll}}(\ep) \otimes \dsig{B}\right)_{ab} =\,\int_{0}^{1}&\rd x_a\,\rd x_b\int_{0}^{1}\rd \eta_a\,\rd \eta_b\,\dsig{B}_{cd}(x_a p_A,x_b p_B)\,\\&\times\Bigg\{I_{2;ac,bd}^{\mathrm{coll}}(\eta_a,\eta_b;\eps\,|\,\eta_a,\eta_b)\frac{f_{a/A}(x_a/\eta_a)}{\eta_a}\frac{f_{b/B}(x_b/\eta_b)}{\eta_b}\\&+I_{2;ac,bd}^{\mathrm{coll}}(\eta_a,\eta_b;\eps\,|\,1,\eta_b)f_{a/A}(x_a)\frac{f_{b/B}(x_b/\eta_b)}{\eta_b}\\&+I_{2;ac,bd}^{\mathrm{coll}}(\eta_a,\eta_b;\eps\,|\,\eta_a,1)\frac{f_{a/A}(x_a/\eta_a)}{\eta_a}f_{b/B}(x_b)\\&+I_{2;ac,bd}^{\mathrm{coll}}(\eta_a,\eta_b;\eps\,|\,1,1)f_{a/A}(x_a)f_{b/B}(x_b)\Bigg\}\,,
\esp
\eeq
where the coefficient functions are defined as:
\begin{align}
    &I_{2;ac,bd}^{\mathrm{coll}}(\eta_a,\eta_b;\eps\,|\,\eta_a,\eta_b) =\, (\eta_a \eta_b)^{2\eps}\,[I_{2;ac,bd}^{\mathrm{coll}}(\eta_a,\eta_b;\eps)]\,,\nonumber\\
    &I_{2;ac,bd}^{\mathrm{coll}}(\eta_a,\eta_b;\eps\,|\,1,\eta_b) =\, (\eta_b)^{2\eps}\,(-\bom{L}_a+[\bom{L}_a])[I_{2;ac,bd}^{\mathrm{coll}}(\eta_a,\eta_b;\eps)]\,,\nonumber\\
    &I_{2;ac,bd}^{\mathrm{coll}}(\eta_a,\eta_b;\eps\,|\,\eta_a,1) =\, (\eta_a)^{2\eps}\,(-\bom{L}_b+[\bom{L}_b])[I_{2;ac,bd}^{\mathrm{coll}}(\eta_a,\eta_b;\eps)]\,,\\
    \nonumber&I_{2;ac,bd}^{\mathrm{coll}}(\eta_a,\eta_b;\eps\,|\,1,1) =\, (-\bom{L}_{ab}+\bom{L}_a\bom{L}_{ab}+\bom{L}_b\bom{L}_{ab}+[\bom{L}_{ab}]-[\bom{L}_a\bom{L}_{ab}]-[\bom{L}_b\bom{L}_{ab}])[I_{2;ac,bd}^{\mathrm{coll}}(\eta_a,\eta_b;\eps)]\,.
\end{align}
The notation on the right-hand side mirrors that introduced in
section~\ref{ssec:distexp}, see in particular eqs.~\eqref{eq:LaCT}--\eqref{eq:coll_coeff_fcns}.
We perform the replacement of integration variables $x_a \to x_a/\eta_a$ and $x_b \to x_b/\eta_b$ whenever appropriate, so that the reduced differential cross section is always evaluated at momenta $x_a p_A$ and $x_b p_B$. For the soft-type contributions we have:
\beq
\bsp
    \left(\bI_{2}^{\mathrm{soft}}(\ep) \otimes \dsig{B}\right)_{ab} 
    &=\,\frac{1}{2}\int_0^1 \rd x_a\, \rd x_b\, \int_0^1 \rd \eta_a\, \int_0^{\eta_a} \rd \eta_b\,\dsig{B}_{cd}(x_a p_A,x_b p_B)\\&\times\Bigg\{I_{2;ac,bd}^{\mathrm{soft}}(\eta_a;\eps\,|\,\eta_a)\frac{f_{a/A}(x_a/\eta_a)}{\eta_a}\frac{f_{b/B}(x_b/\eta_a)}{\eta_a}\\&\quad+I_{2;ac,bd}^{\mathrm{soft}}(\eta_b;\eps\,|\,\eta_b)\frac{f_{a/A}(x_a/\eta_b)}{\eta_b}\frac{f_{b/B}(x_b/\eta_b)}{\eta_b}\\&\quad+\left[I_{2;ac,bd}^{\mathrm{soft}}(\eta_a;\eps\,|\,1)+I_{2;ac,bd}^{\mathrm{soft}}(\eta_b;\eps\,|\,1)\right] f_{a/A}(x_a) f_{b/B}(x_b)\Bigg\}\,,
\esp
\eeq
with the coefficient functions defined as (see eq.~\eqref{eq:soft_coeff_fcns}),
\begin{align}
    &I_{2;ac,bd}^{\mathrm{soft}}(\eta_a;\eps\,|\,\eta_a) =\, (\eta_a)^{4\eps}\,[I_{2;ac,bd}^{\mathrm{soft}}(\eta_a;\eps)]\,,\nonumber\\
    &I_{2;ac,bd}^{\mathrm{soft}}(\eta_b;\eps\,|\,\eta_b) =\, (\eta_b)^{4\eps}\,[I_{2;ac,bd}^{\mathrm{soft}}(\eta_b;\eps)]\,,\nonumber\\
    &I_{2;ac,bd}^{\mathrm{soft}}(\eta_a;\eps\,|\,1) =\, (-\bom{L}_a+[\bom{L}_a])[I_{2;ac,bd}^{\mathrm{soft}}(\eta_a;\eps)]\,,\\\nonumber
    &I_{2;ac,bd}^{\mathrm{soft}}(\eta_b;\eps\,|\,1) =\, (-\bom{L}_b+[\bom{L}_b])[I_{2;ac,bd}^{\mathrm{soft}}(\eta_b;\eps)]\,.
\end{align} 
The notation again mirrors the one introduced in section~\ref{ssec:distexp}.

Putting all of these together, we write the following form for the approximate cross section in terms of the insertion operator $I_2^{(0)}$,
\beq
\bsp
    \int_2 \dsiga{RR}{2}_{ab} =\, \int_0^1 \rd x_a\, \rd x_b\, &\int_0^1 \rd \eta_a\, \int_0^{\eta_a} \rd \eta_b\,\dsig{B}_{cd}(x_a p_A,x_b p_B)\\&\times\Bigg\{I_{2;ac,bd}(\eta_a,\eta_b;\eps\,|\,\eta_a,\eta_b)\frac{f_{a/A}(x_a/\eta_a)}{\eta_a}\frac{f_{b/B}(x_b/\eta_b)}{\eta_b}\\&\quad+I_{2;ac,bd}(\eta_a,\eta_b;\eps\,|\,1,\eta_b)f_{a/A}(x_a)\frac{f_{b/B}(x_b/\eta_b)}{\eta_b}\\&\quad+I_{2;ac,bd}(\eta_a,\eta_b;\eps\,|\,\eta_a,1)\frac{f_{a/A}(x_a/\eta_a)}{\eta_a}f_{b/B}(x_b)\\&\quad+I_{2;ac,bd}(\eta_a,\eta_b;\eps\,|\,\eta_a,\eta_a)\frac{f_{a/A}(x_a/\eta_a)}{\eta_a}\frac{f_{b/B}(x_b/\eta_a)}{\eta_a}\\&\quad+I_{2;ac,bd}(\eta_a,\eta_b;\eps\,|\,\eta_b,\eta_b)\frac{f_{a/A}(x_a/\eta_b)}{\eta_b}\frac{f_{b/B}(x_b/\eta_b)}{\eta_b}\\&\quad+I_{2;ac,bd}(\eta_a,\eta_b;\eps\,|\,1,1)f_{a/A}(x_a)f_{b/B}(x_b)\Bigg\}\,,
    \label{eq:dsig_2_Iop}
\esp
\eeq
where we find it useful to introduce the following notation
\begin{align}
 \nonumber   &I_{2;ac,bd}(\eta_a,\eta_b;\eps\,|\,\eta_a,\eta_b)=\,I^{\rm coll}_{2;ac,bd}(\eta_a,\eta_b;\eps\,|\,\eta_a,\eta_b)
    \,,\\
  \nonumber   &I_{2;ac,bd}(\eta_a,\eta_b;\eps\,|\,1,\eta_b)=\,I^{\rm coll}_{2;ac,bd}(\eta_a,\eta_b;\eps\,|\,1,\eta_b)
    \,,\\
 \nonumber    &I_{2;ac,bd}(\eta_a,\eta_b;\eps\,|\,\eta_a,1)=\,I^{\rm coll}_{2;ac,bd}(\eta_a,\eta_b;\eps\,|\,\eta_a,1)
    \,,\\\label{eq:Iop_shorthands}
    &I_{2;ac,bd}(\eta_a,\eta_b;\eps\,|\,\eta_a,\eta_a)=\,\frac{1}{2}I^{\rm soft}_{2;ac,bd}(\eta_a;\eps\,|\,\eta_a)\,,\\
  \nonumber   &I_{2;ac,bd}(\eta_a,\eta_b;\eps\,|\,\eta_b,\eta_b)=\,\frac{1}{2}I^{\rm soft}_{2;ac,bd}(\eta_b;\eps\,|\,\eta_b)\,,\\
  \nonumber   &I_{2;ac,bd}(\eta_a,\eta_b;\eps\,|\,1,1)=\,I^{\rm coll}_{2;ac,bd}(\eta_a,\eta_b;\eps\,|\,1,1)+\frac{1}{2}I^{\rm soft}_{2;ac,bd}(\eta_a;\eps\,|\,1)+\frac{1}{2}I^{\rm soft}_{2;ac,bd}(\eta_b;\eps\,|\,1)
    \,.
\label{eq:I2-out}
\end{align}

If we follow the previous steps, we can construct the operator $\bI_{2}^{(0)}(\eps)$ for color-singlet production in hadron-hadron collisions, and thus also the integrated approximate double-unresolved cross section $\int_2 \dsiga{RR}{2}_{ab}$ via eq.~\eqref{eq:IntRRA2-IntRRA12}. This quantity needs to added to the double-virtual contribution (together with the corresponding integrated counterterms from the approximate single-unresolved and iterated contributions) to cancel the explicit IR poles. This procedure was carried out in ref.~\cite{DelDuca:2024ovc} for Higgs production in gluon fusion in the Higgs Effective Field Theory (HEFT) approximation, focusing on the purely gluonic subprocess and neglecting light-quark contributions.\footnote{Results involving light quarks have been presented in ref.~\cite{VanThurenhout:2026qmp}.} The gluonic subprocess exhibits the most intricate IR structure among color-singlet production channels. This establishes that our integrated counterterms have the correct IR poles. We present the analytic results for the $\varepsilon$-poles of the insertion operator for Higgs production in gluon fusion in appendix~\ref{app:heft}. We reiterate that the results for integrated counterterms presented here are universal, and can be used to construct the insertion operator for other color-singlet production processes in hadron-hadron collisions.

\section{Conclusion}
\label{sec:conlusion}

In this work, we have carried out the analytic integration of the double-unresolved subtraction terms within the CoLoRFulNNLO framework for hadron-initiated processes. We have focused on color-singlet production, which constitutes a closed and well-defined subset of the subtraction terms required for generic processes in hadronic collisions. 
After a brief review of the general form of the subtraction terms, we discussed how we can expand the integrated counterterms into distributions that can be convoluted with the PDFs. In this formulation the integrated subtraction terms are fully characterized by their coefficient functions, a representation that is particularly advantageous for numerical implementations.

We then turned to the explicit computation of these coefficient functions. 
We classified all the counterterms into integral families that can be reduced to a small set of phase space MIs using IBP identities. The MIs are subsequently evaluated analytically, either via differential equations or direct integration techniques. We find that in all cases the results can be expressed in terms of MPLs evaluated at algebraic arguments (at least up to the order in $\varepsilon$ through which the MIs enter the final results). 

Finally, we assembled the integrated subtraction terms into the $\bI^{(0)}_{2}$ insertion operator. We constructed this operator explicitly for the fully gluonic subprocess of Higgs boson production in the heavy-top effective theory. From the point of view of IR singularity structure, this subprocess represents the most intricate case encountered in color-singlet production. The pole structure of the insertion operator is given in appendix~\ref{app:heft}, and the complete expression, including the finite part, is implemented in the publicly available \texttt{NNLOCAL} code.

The results derived in this paper are directly applicable to more general processes involving jets in the final state. In such cases, however, additional subtraction terms and their integrated counterparts will be required to account for infrared singularities that are absent in pure color-singlet production. We expect that the methods developed and employed here will remain applicable in these more general settings. A systematic extension of the present work to include these contributions is left for future investigations.

\section*{Acknowledgements}

We are grateful to V.~Del Duca and S.~Van Thurenhout for useful discussions and to S.~Van Thurenhout for his comments on the manuscript.
The research of C.D. is supported in part
by the European Union under ERC Consolidator Grant LoCoMotive 1101043686 and by the
Deutsche Forschungsgemeinschaft (DFG, German Research Foundation) under Germany’s
Excellence Strategy – EXC 3107 – Project-ID 53376636. The work of P.M. was supported by the European Research Council (ERC) under the ERC Advanced Grant \textit{Conformal-EIC} (Grant No.~101095857). Views and opinions expressed are
however those of the author(s) only and do not necessarily reflect those of the European Union
or the European Research Council. Neither the European Union nor the granting authority
can be held responsible for them.
This work has been supported by grant K143451 of the National Research, Development and Innovation Fund in Hungary and the Bolyai Fellowship program of the Hungarian Academy of Sciences.

\appendix

\section{Implementing linear constraints}
\label{App:topos}

Here we collect some useful formul\ae\ for algebraic manipulations used to eliminate dependent denominators from expressions. Since the basic ideas are rather simple, we proceed by example. Thus, consider three denominators  $D_1$, $D_2$ and $D_3$ and suppose we have a linear relation among them,
\beq
\al_1 D_1+\al_2 D_2+\al_3 D_3 = \be\,,\qquad \alpha_1\alpha_2\alpha_3\neq0\,.
\label{eq:D123rel}
\eeq
Our goal is to rewrite expressions where all three $D$'s appear together in a form where any one term involves at most two of the three denominators. We must consider essentially three separate cases:
\begin{enumerate}
    \item One of the $D$'s appears only in the numerator, e.g.,
    \beq
    \frac{D_1}{D_2 D_3}\,.
    \eeq
    In this case, we may simply eliminate $D_1$ in the numerator using eq.~\eqref{eq:D123rel}. Using
    \beq
    D_1 = \frac{\be}{\al_1} - \frac{\al_2}{\al_1} D_2 - \frac{\al_3}{\al_1} D_3\,,
    \eeq
    we obtain
    \beq
    \frac{D_1}{D_2 D_3} = 
    \frac{\frac{\be}{\al_1} - \frac{\al_2}{\al_1} D_2 - \frac{\al_3}{\al_1} D_3}{D_2 D_3} = 
    \frac{\be}{\al_1} \frac{1}{D_2 D_3} - \frac{\al_2}{\al_1} \frac{1}{D_3} - \frac{\al_3}{\al_1} \frac{1}{D_2}\,.
    \eeq
    Obviously, $D_1$ no longer appears in the expression and each term on the right-hand side involves only independent denominators.

    \item All $D$'s appear in the denominator and $\be\ne 0$ in eq.~\eqref{eq:D123rel}, e.g.,
    \beq
    \frac{1}{D_1 D_2 D_3}\,.
    \eeq
    In this case, since $\be\ne 0$, we may simply divide eq.~\eqref{eq:D123rel} through by $\be$ to obtain
    \beq
    \frac{\al_1}{\be} D_1 + \frac{\al_2}{\be} D_2 + \frac{\al_3}{\be} D_3 = 1\,,
    \label{eq:D123one}
    \eeq
    and multiply our expression by one in the form of eq.~\eqref{eq:D123one},
    \beq
    \frac{1}{D_1 D_2 D_3} = 
    \frac{\frac{\al_1}{\be} D_1 + \frac{\al_2}{\be} D_2 + \frac{\al_3}{\be} D_3}{D_1 D_2 D_3} =
    \frac{\al_1}{\be} \frac{1}{D_2 D_3} + \frac{\al_2}{\be} \frac{1}{D_1 D_3} + \frac{\al_3}{\be} \frac{1}{D_1 D_2}\,.
    \eeq
    We then cancel one power of some denominator in each term on the right-hand side, and in our example each term already contains at most two of the three $D$'s. Generally, one may need to apply this procedure iteratively to arrive at a full decomposition.

    \item All $D$'s appear in the denominator and $\be = 0$ in eq.~\eqref{eq:D123rel}, e.g.,
    \beq
    \frac{1}{D_1 D_2 D_3}\,.
    \eeq
    Since $\be = 0$, we cannot apply our previous procedure. However, we can now solve eq.~\eqref{eq:D123rel} for, say, $D_1$,
    \beq
    D_1 = -\frac{\al_2}{\al_1} D_2 -\frac{\al_3}{\al_1} D_3\,.
    \eeq
    We can then write
    \beq
    \frac{1}{D_1 D_2 D_3} = \frac{D_1}{D_1^2 D_2 D_3}
    = \frac{-\frac{\al_2}{\al_1} D_2 -\frac{\al_3}{\al_1} D_3}{D_1^2 D_2 D_3}
    = -\frac{\al_2}{\al_1} \frac{1}{D_1^2 D_3} -\frac{\al_3}{\al_1} \frac{1}{D_1^2 D_2}\,.
    \eeq
    Once more, the power of some $D_i$ in the denominator is reduced in each term on the right-hand side, and in our example, the decomposition is already achieved after a single application of this procedure. However, in general, one may need to iterate over several steps.
\end{enumerate}
It is quite obvious that such manipulations extend to cases with more denominators and more constraints. Thus, through repeated applications of these elementary steps, we can rewrite our integrands in forms where each term contains only linearly independent denominators. 

\section{\texorpdfstring{Explicit results for the $\bI_2^{(0)}$ operator for gluon fusion}{Explicit results for the I20 operator for gluon fusion}}
\label{app:heft}

In this section we collect some details on the construction of the insertion operator $\bI_2^{(0)}(\eps)$ for the case of Higgs production in gluon fusion in the HEFT approximation in the absence of light quark contributions.

\begin{figure}[!th]
    \centering
    \includegraphics[width=0.3\linewidth]{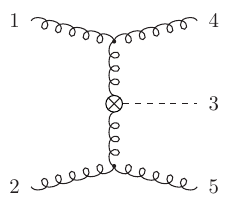}
    \caption{Sample diagram for the purely gluonic subprocess for Higgs production in the HEFT approximation.}
    \label{fig:Hgg}
\end{figure}

The starting point are the integrated counterterms computed in this paper. We need to account for the following set of subtraction terms,
\beq
\bsp
    \Bigg\{&\cC{145}{IFF(0,0)}\,,\,
    \cC{245}{IFF(0,0)}\,,\, 
    \cC{14,25}{IF,IF(0,0)}\,,\,
    \cC{15,24}{IF,IF(0,0)}\,,\,
    \cS{45}{(0,0)}\,,
    \\&
    \cC{145}{IFF(0,0)}\cS{45}{}\,,\,  
    \cC{245}{IFF(0,0)}\cS{45}{}\,,\,
    \cC{14,25}{IF,IF(0,0)}\cS{45}{}\,,\,
    \cC{24,15}{IF,IF(0,0)}\cS{45}{}
    \Bigg\}\,,    
\esp
\eeq
where the particle labels refer to those shown in figure~\ref{fig:Hgg}. The insertion operator can then be cast in the form
\beq
\bsp
    \bI_{2}^{(0)}(\eps) &= 
    \left[\cC{145}{IFF(0,0)}{ }\right]
    +\left[\cC{245}{IFF(0,0)}{ }\right]
    +\left[\cC{14,25}{IF,IF(0,0)}{}\right]
    +\left[\cC{15,24}{IF,IF(0,0)}{}\right]
    +\left[\cS{45}{(0,0)}{}\right]
    \\[0.5em] &
    -\left[\cC{145}{IFF(0,0)}\cS{45}{}{}\right]
    - \left[\cC{245}{IFF(0,0)}\cS{45}{}{}\right]
    -\left[\cC{14,25}{IF,IF(0,0)}\cS{45}{}{}\right]
    - \left[\cC{24,15}{IF,IF(0,0)}\cS{45}{}{}\right]\,.
\esp
\eeq

Following the conventions of ref.~\cite{DelDuca:2024ovc}, we normalize the insertion operator at NNLO accuracy as,
\beq
\bI_{2}(\ep) = \left(\frac{\al_s}{2\pi}\right)^2\frac{e^{2\eps \gamma_E}}{\Gamma^2(1-\eps)} \CA^2\, \bom{\bar{I}}_{2}(\ep)\,.
\eeq
The convolution of the normalized insertion operator $\bom{\bar{I}}_{2}(\ep)$ with the Born cross section can then be described as in eqs.~\eqref{eq:dsig_2_Iop} and~\eqref{eq:Iop_shorthands} (with $I$ replaced by $\bar{I}$ and all indices $a,b,c,d$ are gluon indices). 
Note that we have the symmetry relations,
\beq\bsp
    \bar{I}_{2;gg,gg}(\eta_a,\eta_b;\eps\,|\,\eta_a,1) =\,&\, \bar{I}_{2;gg,gg}(\eta_b,\eta_a;\eps\,|\,1,\eta_b)\,,\\
    \bar{I}_{2;gg,gg}(\eta_a,\eta_b;\eps\,|\,\eta_b,\eta_b) =\,&\,\bar{I}_{2;gg,gg}(\eta_b,\eta_a;\eps\,|\,\eta_a,\eta_a)\,,
\esp\eeq
and furthermore,
\beq\bsp
    \bar{I}_{2;gg,gg}(\eta_a,\eta_b;\eps\,|\,\eta_a,\eta_b) = \,&\, \bar{I}_{2;gg,gg}(\eta_b,\eta_a;\eps\,|\,\eta_a,\eta_b)\,,\\
    \bar{I}_{2;gg,gg}(\eta_a,\eta_b;\eps\,|\,1,1) = \,&\, \bar{I}_{2;gg,gg}(\eta_b,\eta_a;\eps\,|\,1,1)\,.
\esp\eeq
For the $\eps$-poles of the different contributions, we find
\begin{align}
&\bar{I}_{2;gg,gg}(\eta_a,\eta_b;\varepsilon\,|\,\eta_a,\eta_b) = \notag\\
&= \frac{4}{\varepsilon^2}\bigg\{ \frac{1}{2}p_{gg}(\eta_a)p_{gg}(\eta_b) + \frac{3}{2}\frac{(1+\eta_a\eta_b)(1-\eta_a\eta_b+\eta_a^2\eta_b^2)^2}{\eta_a\eta_b(1-\eta_a^2)(1-\eta_b^2)} \bigg\} + \frac{4}{\varepsilon}\bigg\{ - 112 \eta_a^3 - 34 \eta_a^2 \eta_b + \frac{33 \eta_a^2 \eta_b^2}{4}\notag\\
&\quad + \frac{119}{6} + 10 \eta_a - \frac{73 \eta_a^2}{6} + 96 \eta_a^4 + \frac{133 \eta_a\eta_b}{12} + 40 \eta_a^3 \eta_b + \frac{11}{24 (1-\eta_a) (1-\eta_b)} + \frac{41}{4 \eta_a\eta_b} + \frac{55}{12 \eta_a (1-\eta_b)}\notag\\
&\quad + \frac{11}{24 (1+\eta_a) (1+\eta_b)} + \frac{\eta_a\eta_b+3}{6 (\eta_a+\eta_b)^2} - \frac{2 (1-\eta_a) \eta_a^3 (28 \eta_a-97)}{\eta_b^5} + \frac{1}{12 (1+\eta_a) \eta_b} + \frac{\eta_a^2-23 \eta_a-34}{12 (1+\eta_b)}\notag\\
&\quad + \frac{5}{6 (\eta_a+\eta_b)^2 (\eta_a\eta_b-1)} + \frac{112 (1-\eta_a) \eta_a^4}{\eta_b^6} + \frac{(1-\eta_a) \eta_a \left(120 \eta_a^4+201 \eta_a^3-757 \eta_a^2-280 \eta_a+318\right)}{3 \eta_b^3}\notag\\
&\quad + \frac{1}{3 (\eta_a+\eta_b)^2 (\eta_a\eta_b-1)^2} + \frac{1200 \eta_a^6-4092 \eta_a^5-2205 \eta_a^4+11200 \eta_a^3-4440 \eta_a^2-3480 \eta_a+1537}{30 \eta_b^2}\notag\\
&\quad - \frac{(1-\eta_a) \eta_a^2 \left(338 \eta_a^2+263 \eta_a-565\right)}{3 \eta_b^4} + \frac{607 \eta_a^5-1092 \eta_a^4-420 \eta_a^3+1192 \eta_a^2-123 \eta_a-304}{6 \eta_b}\notag\\
&\quad - \frac{55 \eta_a^2-47 \eta_a+58}{12 (1-\eta_b)} + \Big( - \frac{1}{2}\frac{(1+\eta_a\eta_b)(1-\eta_a\eta_b+\eta_a^2\eta_b^2)^2}{\eta_a\eta_b(1-\eta_a^2)(1-\eta_b^2)} \Big)\ln(1-\eta_a\eta_b) + \Big( 8 \eta_a + 4 \eta_a^2 \eta_b + \frac{8}{\eta_a}\notag\\
&\quad - \frac{1}{(1-\eta_a) (1-\eta_b)} + \frac{1}{(1+\eta_a) (1+\eta_b)} + \frac{4}{1-\eta_a} - \frac{2}{\eta_a (1-\eta_b)} + \frac{2 \left(\eta_a^2-\eta_a\right)}{1-\eta_b} + \frac{4 \eta_a^2}{\eta_b} - \frac{2}{(1+\eta_a) \eta_b}\notag\\
&\quad - \frac{2 \left(\eta_b^2+\eta_b+2\right)}{1+\eta_a} \Big)\ln\frac{2}{\eta_a+\eta_b} + \Big( 4 \eta_a - 9 \eta_a^2 + 2 \eta_a^2 \eta_b - 9 \eta_b^2 + 2 \eta_a\eta_b^2 - 7 \eta_a^2 \eta_b^2 + \frac{5 \left(\eta_b^2-\eta_b+2\right)}{1-\eta_a}\notag\\
&\quad - 18 + 4 \eta_b + 3 \eta_a\eta_b - \eta_a\eta_b^3 + \eta_b^4 + \frac{2 \left(\eta_b^2-\eta_b+2\right)}{\eta_a} + \frac{3 \left(\eta_b^2+\eta_b+2\right)}{1+\eta_a} - \frac{9}{2 (1-\eta_a) (1-\eta_b)} - \frac{8}{\eta_a\eta_b}\notag\\
&\quad + \frac{9 \left(\eta_a^2-\eta_a\right)}{2 (1-\eta_b)} + \frac{5 \left(\eta_a^2+\eta_a\right)}{2 (1+\eta_b)} + \frac{1}{2 (1-\eta_a) (\eta_a\eta_b-1)} + \frac{1}{2 (1+\eta_a) (\eta_a\eta_b-1)} - \frac{\eta_b}{(\eta_a+\eta_b) (\eta_a\eta_b-1)}\notag\\
&\quad - \frac{9}{2 \eta_a (1-\eta_b)} - \frac{5}{(1-\eta_a) \eta_b} + \frac{5}{2 \eta_a (1+\eta_b)} - \frac{5}{2 (1+\eta_a) (1+\eta_b)} + \frac{1}{\eta_a (\eta_a+\eta_b)} + \frac{-\eta_b^5-\eta_b^3-2 \eta_b}{\eta_a+\eta_b}\notag\\
&\quad + \frac{9}{1-\eta_b} + \frac{2 \left(\eta_a^2-\eta_a+2\right)}{\eta_b} + \frac{3}{(1+\eta_a) \eta_b} + \frac{5}{1+\eta_b} \Big)\ln\frac{(1-\eta_a^2)\eta_b}{\eta_a+\eta_b} + \Big( - 2 \eta_a\eta_b^2 + \frac{3 \left(\eta_a^2-\eta_a+2\right)}{1-\eta_b}\notag\\
&\quad - 44 \eta_a^2 + 68 \eta_a^4 + 16 \eta_a^3 \eta_b - 10 \eta_b^2 - 8 \eta_a^2 \eta_b^2 - \frac{-3 \eta_b^2+5 \eta_b-4}{1-\eta_a} - \frac{2 \left(\eta_b^2+\eta_b+2\right)}{\eta_a} - \frac{3}{(1-\eta_a) (1-\eta_b)}\notag\\
&\quad - 16 - 4 \eta_a + 8 \eta_a\eta_b - 2 \eta_a^2 \eta_b + \frac{5 \eta_b^2+7 \eta_b+8}{1+\eta_a} - \frac{3}{\eta_a (1-\eta_b)} + \frac{2 \left(58 \eta_a^6-81 \eta_a^4+33 \eta_a^2-4\right)}{\eta_b^2} - \frac{8}{\eta_a\eta_b}\notag\\
&\quad - 4 \eta_b + \frac{2 \left(20 \eta_a^7-34 \eta_a^5+15 \eta_a^3-\eta_a\right)}{\eta_b^3} - \frac{3}{(1-\eta_a) \eta_b} + \frac{5}{(1+\eta_a) \eta_b} + \frac{5 \left(\eta_a^2+\eta_a+2\right)}{1+\eta_b} + \frac{5}{\eta_a (1+\eta_b)}\notag\\
&\quad + \frac{2 \left(64 \eta_a^5-66 \eta_a^3-\eta_a^2+18 \eta_a-2\right)}{\eta_b} - \frac{5}{(1+\eta_a) (1+\eta_b)} \Big)\ln\frac{1+\eta_a}{\eta_a(1+\eta_b)} + \Big( 62 \eta_a^4 - 8 \eta_b + \frac{112 \eta_a^5}{\eta_b^7}\notag\\
&\quad + 12 - 8 \eta_a + 6 \eta_a^2 - 4 \eta_a^2 \eta_b - 4 \eta_a\eta_b^2 + 4 \eta_a^2 \eta_b^2 - \frac{2 \left(2 \eta_b^2-\eta_b+5\right)}{1-\eta_a} - \frac{4 \left(\eta_b^2+2\right)}{\eta_a} - \frac{2 \left(2 \eta_a^2-3 \eta_a+3\right)}{1-\eta_b}\notag\\
&\quad + 10 \eta_a^3 \eta_b + \frac{4}{(1-\eta_a) (1-\eta_b)} + \frac{4}{\eta_a (1-\eta_b)} + \frac{250 \eta_a^4}{\eta_b^6} - \frac{6 \left(25 \eta_a^5-46 \eta_a^3\right)}{\eta_b^5} + \frac{4}{(1-\eta_a) \eta_b} - \frac{2 (\eta_a-1)}{1+\eta_b}\notag\\
&\quad + \frac{2 (\eta_b-1)}{1+\eta_a} - \frac{4 \left(87 \eta_a^4-46 \eta_a^2\right)}{\eta_b^4} + \frac{2 \left(58 \eta_a^6-21 \eta_a^4-55 \eta_a^2+7\right)}{\eta_b^2} + \frac{2 \left(63 \eta_a^5-15 \eta_a^3-2 \eta_a^2-\eta_a-4\right)}{\eta_b}\notag\\
&\quad + 4 \eta_b^2 + \frac{2 \left(20 \eta_a^7-10 \eta_a^5-156 \eta_a^3+39 \eta_a\right)}{\eta_b^3} + \frac{4}{\eta_a\eta_b} \Big)\ln\frac{\eta_a(1+\eta_b)}{\eta_a+\eta_b}\bigg\} + (\eta_a\leftrightarrow\eta_b) + \mathcal{O}(\varepsilon^0) \,,
\label{eq:I2ggggab}
\end{align}
\begin{align}
&\bar{I}_{2;gg,gg}(\eta_a,\eta_b;\varepsilon\,|\,1,\eta_b) = \notag\\
&= - \frac{5p_{gg}(\eta_b)}{\varepsilon^3} - \frac{4}{\varepsilon^2}\bigg\{p_{gg}(\eta_b)\Big[ \frac{55}{24} + \frac{5}{2(1-\eta_a)} + \ln\eta_b - \frac{5}{2}\ln(1-\eta_b) + \frac{3}{2}\ln\frac{1+\eta_b}{2} \Big]\notag\\
&\quad + \frac{2-15\eta_b+2\eta_b^2}{6(1-\eta_b)} + (1+\eta_b)\ln\eta_b \bigg\} + \frac{4}{\varepsilon}\bigg\{p_{gg}(\eta_b)\Big[ \frac{55}{12}\ln(1-\eta_b) + \frac{1}{12}\ln\frac{1+\eta_b}{2} - \frac{5}{2}\ln^2(1-\eta_b)\notag\\
&\quad + \frac{2}{3} + \frac{11\pi^2}{24} + 3\ln(1-\eta_b)\ln\frac{1+\eta_b}{2} - \frac{1}{2}\ln^2\frac{1+\eta_b}{2} + 2\ln\eta_b\ln\frac{2(1-\eta_b)}{1+\eta_b} - \frac{1}{8}\ln^2\eta_b \Big]\notag\\
&\quad + \frac{(1-2\eta_b)(2-\eta_b)}{1-\eta_b}\ln\frac{1+\eta_b}{2} + \frac{121+37\eta_b+156\eta_b^2}{24}\ln\eta_b + \frac{83-402\eta_b+89\eta_b^2}{144(1-\eta_b)} + (1+\eta_b)\Big[ \frac{\pi^2}{2}\notag\\
&\quad + 2\,\mathrm{Li}_2(-\eta_b) - 2\,\mathrm{Li}_2(\eta_b) - \frac{1}{2}\ln^2\eta_b + 2\ln 2\ln\eta_b - \frac{2\ln\eta_b}{1-\eta_a} \Big] + \frac{1}{2}p_{gg}(-\eta_b)\Big[ \ln\eta_b\ln(1+\eta_b) + \frac{\pi^2}{12}\notag\\
&\quad + \mathrm{Li}_2(-\eta_b) - \frac{1}{4}\ln^2\eta_b \Big] + \frac{2-15\eta_b+2\eta_b^2}{3(1-\eta_b)}\Big[ \ln(1-\eta_b) - \frac{1}{1-\eta_a} \Big] + \frac{p_{gg}(\eta_b)}{1-\eta_a}\Big[ - \frac{55}{12} - 3\ln\frac{1+\eta_b}{2}\notag\\
&\quad + 5\ln[(1-\eta_a)(1-\eta_b)] - 2\ln\eta_b \Big]\bigg\} + \mathcal{O}(\varepsilon^0) \,,
\label{eq:I2gggg1b}
\end{align}
\begin{align}
\bar{I}_{2;gg,gg}(\eta_a,\eta_b;\varepsilon\,|\,\eta_a,\eta_a) = \frac{2(\pi^2-1)}{3\varepsilon}\,\frac{\eta_a^3}{1-\eta_a^2} + \mathcal{O}(\varepsilon^0) \,,
\label{eq:eq:I2ggggaa}
\end{align}
\begin{align}
&\bar{I}_{2;gg,gg}(\eta_a,\eta_b;\varepsilon\,|\,1,1) = \notag\\
&= \frac{5}{8\varepsilon^4} + \frac{4}{\varepsilon^3}\bigg\{ \frac{11}{192} + \frac{5}{8(1-\eta_a)} \bigg\} - \frac{1}{\varepsilon^2}\bigg\{ \frac{11\pi^2}{48} - \frac{67}{144} - \frac{5}{2(1-\eta_a)(1-\eta_b)} + \frac{5\ln(1-\eta_a)}{1-\eta_a}\notag\\
&\quad - \frac{11}{12(1-\eta_a)} \bigg\} + \frac{1}{\varepsilon}\bigg\{ - \frac{7}{2}\zeta(3) + \frac{\pi^2}{6}\ln 2 - \frac{1}{3}\ln 2 + \frac{\ln(2-\eta_a-\eta_b)}{2(1-\eta_a)(1-\eta_b)} + \frac{73}{36(1-\eta_a)} - \frac{13\pi^2}{12(1-\eta_a)}\notag\\
&\quad + \frac{119}{108} - \frac{11\pi^2}{144} + \frac{11}{12(1-\eta_a)(1-\eta_b)} - \frac{1}{6(2-\eta_a-\eta_b)^2} + \frac{5\ln^2(1-\eta_a)}{1-\eta_a} - \Big( \frac{11}{(1-\eta_a)(1-\eta_b)}\notag\\
&\quad - \frac{1}{(1-\eta_a)(2-\eta_a-\eta_b)} + \frac{11}{6(1-\eta_a)} \Big)\ln(1-\eta_a)\bigg\} + (\eta_a\leftrightarrow\eta_b) + \mathcal{O}(\varepsilon^0) \,,
\label{eq:I2gggg11}
\end{align}
where we have used the notation
\begin{equation}
  p_{gg}(\eta) = \frac{1}{1-\eta} + \frac{1}{\eta} - 2 + \eta(1-\eta)\,.
\end{equation}

\bibliographystyle{JHEP}
\bibliography{biblio}

@article{VanThurenhout:2026qmp,
    author = "Van Thurenhout, Sam and Del Duca, Vittorio and Duhr, Claude and Fek{\'e}sh{\'a}zy, Levente and Guadagni, Flavio and Mukherjee, Pooja and Somogyi, Gabor and Tramontano, Francesco",
    title = "{CoLoRFulNNLO for color-singlet processes: An update on NNLOCAL}",
    eprint = "2605.31221",
    archivePrefix = "arXiv",
    primaryClass = "hep-ph",
    reportNumber = "BONN-TH-2026-12",
    doi = "10.22323/1.521.0016",
    journal = "PoS",
    volume = "LL2026",
    pages = "016",
    year = "2026"
}

@article{Somogyi:2011ir,
    author = "Somogyi, Gabor",
    title = "{Angular integrals in d dimensions}",
    eprint = "1101.3557",
    archivePrefix = "arXiv",
    primaryClass = "hep-ph",
    reportNumber = "DESY-11-004, SFB-CPP-11-02, LPN11-03",
    doi = "10.1063/1.3615515",
    journal = "J. Math. Phys.",
    volume = "52",
    pages = "083501",
    year = "2011"
}

@article{Czakon:2005rk,
    author = "Czakon, M.",
    title = "{Automatized analytic continuation of Mellin-Barnes integrals}",
    eprint = "hep-ph/0511200",
    archivePrefix = "arXiv",
    reportNumber = "WUE-ITP-2005-014",
    doi = "10.1016/j.cpc.2006.07.002",
    journal = "Comput. Phys. Commun.",
    volume = "175",
    pages = "559--571",
    year = "2006"
}

@article{Tausk:1999vh,
    author = "Tausk, J. B.",
    title = "{Non-planar massless two-loop Feynman diagrams with four on-shell legs}",
    eprint = "hep-ph/9909506",
    archivePrefix = "arXiv",
    reportNumber = "FREIBURG-THEP-99-10",
    doi = "10.1016/S0370-2693(99)01277-0",
    journal = "Phys. Lett. B",
    volume = "469",
    pages = "225--234",
    year = "1999"
}

@article{Smirnov:1999gc,
    author = "Smirnov, Vladimir A.",
    title = "{Analytical result for dimensionally regularized massless on-shell double box}",
    eprint = "hep-ph/9905323",
    archivePrefix = "arXiv",
    doi = "10.1016/S0370-2693(99)00777-7",
    journal = "Phys. Lett. B",
    volume = "460",
    pages = "397--404",
    year = "1999"
}

@article{Maitre:2007kp,
    author = "Maitre, Daniel",
    title = "{Extension of HPL to complex arguments}",
    eprint = "hep-ph/0703052",
    archivePrefix = "arXiv",
    reportNumber = "ZH-TH-5-07",
    doi = "10.1016/j.cpc.2011.11.015",
    journal = "Comput. Phys. Commun.",
    volume = "183",
    pages = "846",
    year = "2012"
}

@article{Panzer:2014caa,
    author = "Panzer, Erik",
    title = "{Algorithms for the symbolic integration of hyperlogarithms with applications to Feynman integrals}",
    eprint = "1403.3385",
    archivePrefix = "arXiv",
    primaryClass = "hep-th",
    doi = "10.1016/j.cpc.2014.10.019",
    journal = "Comput. Phys. Commun.",
    volume = "188",
    pages = "148--166",
    year = "2015"
}

@article{Kardos:2025klp,
    author = "Kardos, Adam and Moch, Sven-Olaf and Schnetz, Oliver",
    title = "{HyperFORM: a FORM package for parametric integration with hyperlogarithms}",
    eprint = "2511.19992",
    archivePrefix = "arXiv",
    primaryClass = "hep-ph",
    doi = "10.1140/epjc/s10052-026-15588-1",
    journal = "Eur. Phys. J. C",
    volume = "86",
    number = "6",
    pages = "659",
    year = "2026"
}

@article{Ablinger:2014yaa,
    author = {Ablinger, Jakob and Bl{\"u}mlein, Johannes and Raab, Clemens and Schneider, Carsten and Wi{\ss}brock, Fabian},
    title = "{Calculating Massive 3-loop Graphs for Operator Matrix Elements by the Method of Hyperlogarithms}",
    eprint = "1403.1137",
    archivePrefix = "arXiv",
    primaryClass = "hep-ph",
    reportNumber = "DESY-13-063, DO-TH-14-02, SFB-CPP-14-12, LPN-14-046, HIGGSTOOLS --14-005",
    doi = "10.1016/j.nuclphysb.2014.04.007",
    journal = "Nucl. Phys. B",
    volume = "885",
    pages = "409--447",
    year = "2014"
}

@article{Anastasiou:2013srw,
    author = "Anastasiou, Charalampos and Duhr, Claude and Dulat, Falko and Mistlberger, Bernhard",
    title = "{Soft triple-real radiation for Higgs production at N3LO}",
    eprint = "1302.4379",
    archivePrefix = "arXiv",
    primaryClass = "hep-ph",
    reportNumber = "IPPP-13-08, DCPT-13-16",
    doi = "10.1007/JHEP07(2013)003",
    journal = "JHEP",
    volume = "07",
    pages = "003",
    year = "2013"
}

@article{Bogner:2014mha,
    author = "Bogner, Christian and Brown, Francis",
    title = "{Feynman integrals and iterated integrals on moduli spaces of curves of genus zero}",
    eprint = "1408.1862",
    archivePrefix = "arXiv",
    primaryClass = "hep-th",
    doi = "10.4310/CNTP.2015.v9.n1.a3",
    journal = "Commun. Num. Theor. Phys.",
    volume = "09",
    pages = "189--238",
    year = "2015"
}

@article{Brown:2008um,
    author = "Brown, Francis",
    title = "{The Massless higher-loop two-point function}",
    eprint = "0804.1660",
    archivePrefix = "arXiv",
    primaryClass = "math.AG",
    doi = "10.1007/s00220-009-0740-5",
    journal = "Commun. Math. Phys.",
    volume = "287",
    pages = "925--958",
    year = "2009"
}

@article{Binoth:2000ps,
    author = "Binoth, T. and Heinrich, G.",
    title = "{An automatized algorithm to compute infrared divergent multi-loop integrals}",
    eprint = "hep-ph/0004013",
    archivePrefix = "arXiv",
    reportNumber = "LAPTH-789-00, LPT-ORSAY-00-37",
    doi = "10.1016/S0550-3213(00)00429-6",
    journal = "Nucl. Phys. B",
    volume = "585",
    pages = "741--759",
    year = "2000"
}

@article{Smirnov:2002pj,
    author = "Smirnov, Vladimir A.",
    title = "{Applied asymptotic expansions in momenta and masses}",
    journal = "Springer Tracts Mod. Phys.",
    volume = "177",
    pages = "1--262",
    year = "2002"
}

@article{Beneke:1997zp,
    author = "Beneke, M. and Smirnov, Vladimir A.",
    title = "{Asymptotic expansion of Feynman integrals near threshold}",
    eprint = "hep-ph/9711391",
    archivePrefix = "arXiv",
    reportNumber = "CERN-TH-97-315",
    doi = "10.1016/S0550-3213(98)00138-2",
    journal = "Nucl. Phys. B",
    volume = "522",
    pages = "321--344",
    year = "1998"
}

@article{Pak:2010pt,
    author = "Pak, A. and Smirnov, A.",
    title = "{Geometric approach to asymptotic expansion of Feynman integrals}",
    eprint = "1011.4863",
    archivePrefix = "arXiv",
    primaryClass = "hep-ph",
    doi = "10.1140/epjc/s10052-011-1626-1",
    journal = "Eur. Phys. J. C",
    volume = "71",
    pages = "1626",
    year = "2011"
}

@article{Bitoun:2017nre,
    author = "Bitoun, Thomas and Bogner, Christian and Klausen, Rene Pascal and Panzer, Erik",
    title = "{Feynman integral relations from parametric annihilators}",
    eprint = "1712.09215",
    archivePrefix = "arXiv",
    primaryClass = "hep-th",
    doi = "10.1007/s11005-018-1114-8",
    journal = "Lett. Math. Phys.",
    volume = "109",
    number = "3",
    pages = "497--564",
    year = "2019"
}

@article{Meyer:2016slj,
    author = "Meyer, Christoph",
    title = "{Transforming differential equations of multi-loop Feynman integrals into canonical form}",
    eprint = "1611.01087",
    archivePrefix = "arXiv",
    primaryClass = "hep-ph",
    reportNumber = "HU-EP-16-24",
    doi = "10.1007/JHEP04(2017)006",
    journal = "JHEP",
    volume = "04",
    pages = "006",
    year = "2017"
}

@article{Lee:1964is,
    author = "Lee, T. D. and Nauenberg, M.",
    editor = "Feinberg, G.",
    title = "{Degenerate Systems and Mass Singularities}",
    doi = "10.1103/PhysRev.133.B1549",
    journal = "Phys. Rev.",
    volume = "133",
    pages = "B1549--B1562",
    year = "1964"
}

@article{Kinoshita:1962ur,
    author = "Kinoshita, T.",
    title = "{Mass singularities of Feynman amplitudes}",
    doi = "10.1063/1.1724268",
    journal = "J. Math. Phys.",
    volume = "3",
    pages = "650--677",
    year = "1962"
}

@article{Maitre:2005uu,
    author = "Maitre, D",
    title = "{HPL, a mathematica implementation of the harmonic polylogarithms}",
    eprint = "hep-ph/0507152",
    archivePrefix = "arXiv",
    reportNumber = "ZU-TH-14-05",
    doi = "10.1016/j.cpc.2005.10.008",
    journal = "Comput. Phys. Commun.",
    volume = "174",
    pages = "222--240",
    year = "2006"
}

@article{Remiddi:1999ew,
    author = "Remiddi, E. and Vermaseren, J. A. M.",
    title = "{Harmonic polylogarithms}",
    eprint = "hep-ph/9905237",
    archivePrefix = "arXiv",
    reportNumber = "NIKHEF-99-005, TTP-99-08",
    doi = "10.1142/S0217751X00000367",
    journal = "Int. J. Mod. Phys. A",
    volume = "15",
    pages = "725--754",
    year = "2000"
}

@article{tHooft:1972tcz,
	author = {'t Hooft, Gerard and Veltman, M. J. G.},
	doi = {10.1016/0550-3213(72)90279-9},
	journal = {Nucl. Phys. B},
	pages = {189--213},
	title = {{Regularization and Renormalization of Gauge Fields}},
	volume = {44},
	year = {1972}}

@article{Cicuta:1972jf,
	author = {Cicuta, G. M. and Montaldi, E.},
	doi = {10.1007/BF02756527},
	journal = {Lett. Nuovo Cim.},
	pages = {329--332},
	title = {{Analytic renormalization via continuous space dimension}},
	volume = {4},
	year = {1972}}

@article{Bollini:1972ui,
	author = {Bollini, C. G. and Giambiagi, J. J.},
	doi = {10.1007/BF02895558},
	journal = {Nuovo Cim. B},
	pages = {20--26},
	title = {{Dimensional Renormalization: The Number of Dimensions as a Regularizing Parameter}},
	volume = {12},
	year = {1972}}

@article{Anastasiou:2003yy,
    author = "Anastasiou, Charalampos and Dixon, Lance J. and Melnikov, Kirill and Petriello, Frank",
    title = "{Dilepton rapidity distribution in the Drell-Yan process at NNLO in QCD}",
    eprint = "hep-ph/0306192",
    archivePrefix = "arXiv",
    reportNumber = "SLAC-PUB-10000, UH-511-1029-03",
    doi = "10.1103/PhysRevLett.91.182002",
    journal = "Phys. Rev. Lett.",
    volume = "91",
    pages = "182002",
    year = "2003"
}

@article{smirnov2010numbermasterintegralsfinite,
    author = "Smirnov, A. V. and Petukhov, A. V.",
    title = "{The Number of Master Integrals is Finite}",
    eprint = "1004.4199",
    archivePrefix = "arXiv",
    primaryClass = "hep-th",
    doi = "10.1007/s11005-010-0450-0",
    journal = "Lett. Math. Phys.",
    volume = "97",
    pages = "37--44",
    year = "2011"
}

@article{Tkachov:1981wb,
	author = {Tkachov, F. V.},
	doi = {10.1016/0370-2693(81)90288-4},
	journal = {Phys. Lett. B},
	pages = {65--68},
	title = {{A theorem on analytical calculability of 4-loop renormalization group functions}},
	volume = {100},
	year = {1981}}

@article{DelDuca:2025yph,
    author = "Del Duca, Vittorio and Somogyi, G{\'a}bor and Tramontano, Francesco",
    title = "{CoLoRFulNNLO for hadron collisions: regularizing initial-state double real emissions}",
    eprint = "2512.05192",
    archivePrefix = "arXiv",
    primaryClass = "hep-ph",
    doi = "10.1007/JHEP07(2026)207",
    journal = "JHEP",
    volume = "07",
    pages = "207",
    year = "2026"
}

@article{Duhr:2019tlz,
    author = "Duhr, Claude and Dulat, Falko",
    title = "{PolyLogTools \textemdash{} polylogs for the masses}",
    eprint = "1904.07279",
    archivePrefix = "arXiv",
    primaryClass = "hep-th",
    reportNumber = "CP3-19-17, CERN-TH-2019-045, SLAC-PUB-17423",
    doi = "10.1007/JHEP08(2019)135",
    journal = "JHEP",
    volume = "08",
    pages = "135",
    year = "2019"
}

@article{DelDuca:2024ovc,
    author = "Del Duca, V. and Duhr, C. and Fek{\'e}sh{\'a}zy, L. and Guadagni, F. and Mukherjee, P. and Somogyi, G. and Tramontano, F. and Van Thurenhout, S.",
    title = "{NNLOCAL: completely local subtractions for color-singlet production in hadron collisions}",
    eprint = "2412.21028",
    archivePrefix = "arXiv",
    primaryClass = "hep-ph",
    reportNumber = "DESY-24-211, BONN-TH-2024-18",
    doi = "10.1007/JHEP05(2025)151",
    journal = "JHEP",
    volume = "05",
    pages = "151",
    year = "2025"
}

@article{Gehrmann-DeRidder:2005btv,
    author = "Gehrmann-De Ridder, A. and Gehrmann, T. and Glover, E. W. Nigel",
    title = "{Antenna subtraction at NNLO}",
    eprint = "hep-ph/0505111",
    archivePrefix = "arXiv",
    reportNumber = "ZU-TH-07-05, IPPP-05-18",
    doi = "10.1088/1126-6708/2005/09/056",
    journal = "JHEP",
    volume = "09",
    pages = "056",
    year = "2005"
}

@article{Czakon:2014oma,
    author = "Czakon, M. and Heymes, D.",
    title = "{Four-dimensional formulation of the sector-improved residue subtraction scheme}",
    eprint = "1408.2500",
    archivePrefix = "arXiv",
    primaryClass = "hep-ph",
    reportNumber = "TTK-14-16",
    doi = "10.1016/j.nuclphysb.2014.11.006",
    journal = "Nucl. Phys. B",
    volume = "890",
    pages = "152--227",
    year = "2014"
}

@article{Caola:2017dug,
    author = {Caola, Fabrizio and Melnikov, Kirill and R{\"o}ntsch, Raoul},
    title = "{Nested soft-collinear subtractions in NNLO QCD computations}",
    eprint = "1702.01352",
    archivePrefix = "arXiv",
    primaryClass = "hep-ph",
    reportNumber = "CERN-TH-2017-029, IPPP-17-10, TTP17-003",
    doi = "10.1140/epjc/s10052-017-4774-0",
    journal = "Eur. Phys. J. C",
    volume = "77",
    number = "4",
    pages = "248",
    year = "2017"
}

@article{Cacciari:2015jma,
    author = "Cacciari, Matteo and Dreyer, Fr{\'e}d{\'e}ric A. and Karlberg, Alexander and Salam, Gavin P. and Zanderighi, Giulia",
    title = "{Fully Differential Vector-Boson-Fusion Higgs Production at Next-to-Next-to-Leading Order}",
    eprint = "1506.02660",
    archivePrefix = "arXiv",
    primaryClass = "hep-ph",
    reportNumber = "CERN-PH-TH-2015-127, OUTP-15-12P",
    doi = "10.1103/PhysRevLett.115.082002",
    journal = "Phys. Rev. Lett.",
    volume = "115",
    number = "8",
    pages = "082002",
    year = "2015",
    note = "[Erratum: Phys.Rev.Lett. 120, 139901 (2018)]"
}

@article{Magnea:2018hab,
    author = "Magnea, L. and Maina, E. and Pelliccioli, G. and Signorile-Signorile, C. and Torrielli, P. and Uccirati, S.",
    title = "{Local analytic sector subtraction at NNLO}",
    eprint = "1806.09570",
    archivePrefix = "arXiv",
    primaryClass = "hep-ph",
    doi = "10.1007/JHEP12(2018)107",
    journal = "JHEP",
    volume = "12",
    pages = "107",
    year = "2018",
    note = "[Erratum: JHEP 06, 013 (2019)]"
}

@article{Herzog:2018ily,
    author = "Herzog, Franz",
    title = "{Geometric IR subtraction for final state real radiation}",
    eprint = "1804.07949",
    archivePrefix = "arXiv",
    primaryClass = "hep-ph",
    doi = "10.1007/JHEP08(2018)006",
    journal = "JHEP",
    volume = "08",
    pages = "006",
    year = "2018"
}

@article{Somogyi:2006da,
    author = "Somogyi, Gabor and Tr{\'o}cs{\'a}nyi, Zoltan and Del Duca, Vittorio",
    title = "{A Subtraction scheme for computing QCD jet cross sections at NNLO: Regularization of doubly-real emissions}",
    eprint = "hep-ph/0609042",
    archivePrefix = "arXiv",
    reportNumber = "DFTT-15-2006",
    doi = "10.1088/1126-6708/2007/01/070",
    journal = "JHEP",
    volume = "01",
    pages = "070",
    year = "2007"
}

@article{Somogyi:2005xz,
    author = "Somogyi, Gabor and Tr{\'o}cs{\'a}nyi, Zoltan and Del Duca, Vittorio",
    title = "{Matching of singly- and doubly-unresolved limits of tree-level QCD squared matrix elements}",
    eprint = "hep-ph/0502226",
    archivePrefix = "arXiv",
    reportNumber = "DFTT-05-05",
    doi = "10.1088/1126-6708/2005/06/024",
    journal = "JHEP",
    volume = "06",
    pages = "024",
    year = "2005"
}

@article{Somogyi:2006db,
    author = "Somogyi, Gabor and Tr{\'o}cs{\'a}nyi, Zoltan",
    title = "{A Subtraction scheme for computing QCD jet cross sections at NNLO: Regularization of real-virtual emission}",
    eprint = "hep-ph/0609043",
    archivePrefix = "arXiv",
    doi = "10.1088/1126-6708/2007/01/052",
    journal = "JHEP",
    volume = "01",
    pages = "052",
    year = "2007"
}

@article{DelDuca:2015zqa,
    author = "Del Duca, Vittorio and Duhr, Claude and Somogyi, G{\'a}bor and Tramontano, Francesco and Tr{\'o}cs{\'a}nyi, Zolt{\'a}n",
    title = "{Higgs boson decay into b-quarks at NNLO accuracy}",
    eprint = "1501.07226",
    archivePrefix = "arXiv",
    primaryClass = "hep-ph",
    reportNumber = "CERN-PH-TH-2015-005, CP3-14-82",
    doi = "10.1007/JHEP04(2015)036",
    journal = "JHEP",
    volume = "04",
    pages = "036",
    year = "2015"
}

@article{DelDuca:2016csb,
    author = "Del Duca, Vittorio and Duhr, Claude and Kardos, Adam and Somogyi, G{\'a}bor and Tr{\'o}cs{\'a}nyi, Zolt{\'a}n",
    title = "{Three-Jet Production in Electron-Positron Collisions at Next-to-Next-to-Leading Order Accuracy}",
    eprint = "1603.08927",
    archivePrefix = "arXiv",
    primaryClass = "hep-ph",
    doi = "10.1103/PhysRevLett.117.152004",
    journal = "Phys. Rev. Lett.",
    volume = "117",
    number = "15",
    pages = "152004",
    year = "2016"
}

@article{DelDuca:2016ily,
    author = "Del Duca, Vittorio and Duhr, Claude and Kardos, Adam and Somogyi, G{\'a}bor and Sz{\H{o}}r, Zolt{\'a}n and Tr{\'o}cs{\'a}nyi, Zolt{\'a}n and Tulip{\'a}nt, Zolt{\'a}n",
    title = "{Jet production in the CoLoRFulNNLO method: event shapes in electron-positron collisions}",
    eprint = "1606.03453",
    archivePrefix = "arXiv",
    primaryClass = "hep-ph",
    reportNumber = "CERN-TH-2016-138, CP3-16-29, NSF-KITP-16-084",
    doi = "10.1103/PhysRevD.94.074019",
    journal = "Phys. Rev. D",
    volume = "94",
    number = "7",
    pages = "074019",
    year = "2016"
}

@article{Somogyi:2020mmk,
    author = "Somogyi, G{\'a}bor and Tramontano, Francesco",
    title = "{Fully exclusive heavy quark-antiquark pair production from a colourless initial state at NNLO in QCD}",
    eprint = "2007.15015",
    archivePrefix = "arXiv",
    primaryClass = "hep-ph",
    doi = "10.1007/JHEP11(2020)142",
    journal = "JHEP",
    volume = "11",
    pages = "142",
    year = "2020"
}

@article{VanThurenhout:2024hmd,
    author = "Van Thurenhout, S. and Del Duca, V. and Duhr, C. and Fek{\'e}sh{\'a}zy, L. and Guadagni, F. and Mukherjee, P. and Somogyi, G. and Tramontano, F.",
    title = "{CoLoRFul for Hadron Collisions: Integrating the Counterterms}",
    eprint = "2412.12750",
    archivePrefix = "arXiv",
    primaryClass = "hep-ph",
    reportNumber = "DESY-24-190",
    doi = "10.5506/APhysPolBSupp.18.6-A31",
    journal = "Acta Phys. Polon. Supp.",
    volume = "18",
    number = "6",
    pages = "6--A31",
    year = "2025"
}

@article{Fekeshazy:2025ktp,
    author = "Fek{\'e}sh{\'a}zy, Levente and Somogyi, Gabor and Van Thurenhout, Sam",
    title = "{CoLoRFulNNLO for hadron collisions: integrating the iterated single-unresolved subtraction terms}",
    eprint = "2512.24403",
    archivePrefix = "arXiv",
    primaryClass = "hep-ph",
    doi = "10.1007/JHEP05(2026)035",
    journal = "JHEP",
    volume = "05",
    pages = "035",
    year = "2026"
}

@article{Guadagni:2026bby,
    author = "Guadagni, Flavio and Del Duca, Vittorio and Duhr, Claude and Fek{\'e}sh{\'a}zy, Levente and Mukherjee, Pooja and Somogyi, G{\'a}bor and Tramontano, Francesco and Van Thurenhout, Sam",
    title = "{NNLOCAL: completely local subtractions}",
    eprint = "2601.02033",
    archivePrefix = "arXiv",
    primaryClass = "hep-ph",
    doi = "10.22323/1.485.0243",
    journal = "PoS",
    volume = "EPS-HEP2025",
    pages = "243",
    year = "2026"
}

@article{Anastasiou:2002yz,
    author = "Anastasiou, Charalampos and Melnikov, Kirill",
    title = "{Higgs boson production at hadron colliders in NNLO QCD}",
    eprint = "hep-ph/0207004",
    archivePrefix = "arXiv",
    reportNumber = "SLAC-PUB-9273",
    doi = "10.1016/S0550-3213(02)00837-4",
    journal = "Nucl. Phys. B",
    volume = "646",
    pages = "220--256",
    year = "2002"
}

@article{Chetyrkin:1981qh,
    author = "Chetyrkin, K. G. and Tkachov, F. V.",
    title = "{Integration by parts: The algorithm to calculate $\beta$-functions in 4 loops}",
    doi = "10.1016/0550-3213(81)90199-1",
    journal = "Nucl. Phys. B",
    volume = "192",
    pages = "159--204",
    year = "1981"
}

@article{Goncharov:1998kja,
	archiveprefix = {arXiv},
	author = {Goncharov, Alexander B.},
	doi = {10.4310/MRL.1998.v5.n4.a7},
	eprint = {1105.2076},
	journal = {Math. Res. Lett.},
	pages = {497--516},
	primaryclass = {math.AG},
	title = {{Multiple polylogarithms, cyclotomy and modular complexes}},
	volume = {5},
	year = {1998}}

@article{henn2013multiloop,
  title={Multiloop integrals in dimensional regularization made simple},
  author={Henn, Johannes M},
  journal={Physical review letters},
  volume={110},
  number={25},
  pages={251601},
  year={2013},
  publisher={APS}
}

@article{remiddi1997differential,
  title={Differential equations for Feynman graph amplitudes},
  author={Remiddi, Ettore},
  journal={Il Nuovo Cimento A (1971-1996)},
  volume={110},
  number={12},
  pages={1435--1452},
  year={1997},
  publisher={Springer}
}

@article{kotikov1991differential,
  title={Differential equation method. The calculation of N-point Feynman diagrams},
  author={Kotikov, AV},
  journal={Physics Letters B},
  volume={267},
  number={1},
  pages={123--127},
  year={1991},
  publisher={Elsevier}
}

@article{Kotikov:1991pm,
    author = "Kotikov, A. V.",
    title = "{Differential equation method: The Calculation of N point Feynman diagrams}",
    doi = "10.1016/0370-2693(91)90536-Y",
    journal = "Phys. Lett. B",
    volume = "267",
    pages = "123--127",
    year = "1991",
    note = "[Erratum: Phys.Lett.B 295, 409--409 (1992)]"
}

@article{Gehrmann:1999as,
    author = "Gehrmann, T. and Remiddi, E.",
    title = "{Differential equations for two-loop four-point functions}",
    eprint = "hep-ph/9912329",
    archivePrefix = "arXiv",
    reportNumber = "TTP-99-49",
    doi = "10.1016/S0550-3213(00)00223-6",
    journal = "Nucl. Phys. B",
    volume = "580",
    pages = "485--518",
    year = "2000"
}

@article{Meyer:2017joq,
    author = "Meyer, Christoph",
    title = "{Algorithmic transformation of multi-loop master integrals to a canonical basis with CANONICA}",
    eprint = "1705.06252",
    archivePrefix = "arXiv",
    primaryClass = "hep-ph",
    reportNumber = "HU-EP-17-10",
    doi = "10.1016/j.cpc.2017.09.014",
    journal = "Comput. Phys. Commun.",
    volume = "222",
    pages = "295--312",
    year = "2018"
}

@article{Maierhofer:2017gsa,
    author = {Maierh{\"o}fer, Philipp and Usovitsch, Johann and Uwer, Peter},
    title = "{Kira{\textemdash}A Feynman integral reduction program}",
    eprint = "1705.05610",
    archivePrefix = "arXiv",
    primaryClass = "hep-ph",
    doi = "10.1016/j.cpc.2018.04.012",
    journal = "Comput. Phys. Commun.",
    volume = "230",
    pages = "99--112",
    year = "2018"
}

@article{Klappert:2020nbg,
    author = {Klappert, Jonas and Lange, Fabian and Maierh{\"o}fer, Philipp and Usovitsch, Johann},
    title = "{Integral reduction with Kira 2.0 and finite field methods}",
    eprint = "2008.06494",
    archivePrefix = "arXiv",
    primaryClass = "hep-ph",
    reportNumber = "TTK-20-24, P3H-20-041, FR-PHENO-2020-11, MITP/20-044",
    doi = "10.1016/j.cpc.2021.108024",
    journal = "Comput. Phys. Commun.",
    volume = "266",
    pages = "108024",
    year = "2021"
}

@article{Kosower:2002su,
    author = "Kosower, David A.",
    title = "{Multiple singular emission in gauge theories}",
    eprint = "hep-ph/0212097",
    archivePrefix = "arXiv",
    reportNumber = "SACLAY-SPHT-T02-174",
    doi = "10.1103/PhysRevD.67.116003",
    journal = "Phys. Rev. D",
    volume = "67",
    pages = "116003",
    year = "2003"
}

@article{DelDuca:1999iql,
    author = "Del Duca, Vittorio and Frizzo, Alberto and Maltoni, Fabio",
    title = "{Factorization of tree QCD amplitudes in the high-energy limit and in the collinear limit}",
    eprint = "hep-ph/9909464",
    archivePrefix = "arXiv",
    reportNumber = "DFTT-45-99",
    doi = "10.1016/S0550-3213(99)00657-4",
    journal = "Nucl. Phys. B",
    volume = "568",
    pages = "211--262",
    year = "2000"
}

@article{Catani:1998nv,
    author = "Catani, Stefano and Grazzini, Massimiliano",
    title = "{Collinear factorization and splitting functions for next-to-next-to-leading order QCD calculations}",
    eprint = "hep-ph/9810389",
    archivePrefix = "arXiv",
    reportNumber = "CERN-TH-98-325, ETH-TH-98-27",
    doi = "10.1016/S0370-2693(98)01513-5",
    journal = "Phys. Lett. B",
    volume = "446",
    pages = "143--152",
    year = "1999"
}

@article{Campbell:1997hg,
    author = "Campbell, John M. and Glover, E. W. Nigel",
    title = "{Double unresolved approximations to multiparton scattering amplitudes}",
    eprint = "hep-ph/9710255",
    archivePrefix = "arXiv",
    reportNumber = "DTP-97-82",
    doi = "10.1016/S0550-3213(98)00295-8",
    journal = "Nucl. Phys. B",
    volume = "527",
    pages = "264--288",
    year = "1998"
}

@article{Bassetto:1983mvz,
    author = "Bassetto, A. and Ciafaloni, M. and Marchesini, G.",
    title = "{Jet Structure and Infrared Sensitive Quantities in Perturbative QCD}",
    doi = "10.1016/0370-1573(83)90083-2",
    journal = "Phys. Rept.",
    volume = "100",
    pages = "201--272",
    year = "1983"
}

@article{Altarelli:1977zs,
    author = "Altarelli, Guido and Parisi, G.",
    title = "{Asymptotic Freedom in Parton Language}",
    reportNumber = "LPTENS-77-6",
    doi = "10.1016/0550-3213(77)90384-4",
    journal = "Nucl. Phys. B",
    volume = "126",
    pages = "298--318",
    year = "1977"
}

@article{Heinrich:2008si,
    author = "Heinrich, Gudrun",
    title = "{Sector Decomposition}",
    eprint = "0803.4177",
    archivePrefix = "arXiv",
    primaryClass = "hep-ph",
    reportNumber = "IPPP-08-16, DCPT-08-32",
    doi = "10.1142/S0217751X08040263",
    journal = "Int. J. Mod. Phys. A",
    volume = "23",
    pages = "1457--1486",
    year = "2008"
}

@article{Dubovyk:2022obc,
    author = "Dubovyk, Ievgen and Gluza, Janusz and Somogyi, Gabor",
    title = "{Mellin-Barnes Integrals: A Primer on Particle Physics Applications}",
    eprint = "2211.13733",
    archivePrefix = "arXiv",
    primaryClass = "hep-ph",
    doi = "10.1007/978-3-031-14272-7",
    journal = "Lect. Notes Phys.",
    volume = "1008",
    pages = "pp.",
    year = "2022"
}

@article{Boughezal:2010mc,
    author = "Boughezal, Radja and Gehrmann-De Ridder, Aude and Ritzmann, Mathias",
    title = "{Antenna subtraction at NNLO with hadronic initial states: double real radiation for initial-initial configurations with two quark flavours}",
    eprint = "1011.6631",
    archivePrefix = "arXiv",
    primaryClass = "hep-ph",
    reportNumber = "ANL-HEP-PR-10-58",
    doi = "10.1007/JHEP02(2011)098",
    journal = "JHEP",
    volume = "02",
    pages = "098",
    year = "2011"
}

@article{Gehrmann-DeRidder:2012too,
    author = "Gehrmann-De Ridder, Aude and Gehrmann, Thomas and Ritzmann, Mathias",
    title = "{Antenna subtraction at NNLO with hadronic initial states: double real initial-initial configurations}",
    eprint = "1207.5779",
    archivePrefix = "arXiv",
    primaryClass = "hep-ph",
    reportNumber = "ZU-TH-15-12, SACLAY-IPHT-T12-061",
    doi = "10.1007/JHEP10(2012)047",
    journal = "JHEP",
    volume = "10",
    pages = "047",
    year = "2012"
}

@article{Jantzen:2012mw,
    author = "Jantzen, Bernd and Smirnov, Alexander V. and Smirnov, Vladimir A.",
    title = "{Expansion by regions: revealing potential and Glauber regions automatically}",
    eprint = "1206.0546",
    archivePrefix = "arXiv",
    primaryClass = "hep-ph",
    reportNumber = "TTK-12-21, TTP12-015, SFB-CPP-12-31",
    doi = "10.1140/epjc/s10052-012-2139-2",
    journal = "Eur. Phys. J. C",
    volume = "72",
    pages = "2139",
    year = "2012"
}

\end{document}